\documentclass{article}

\usepackage{PRIMEarxiv}
\usepackage[T1]{fontenc}
\usepackage{microtype}
\usepackage{graphicx}
\usepackage{amsmath,amssymb}
\usepackage{array}
\usepackage{algorithm,algpseudocode}
\usepackage{multirow}
\usepackage[table]{xcolor}
\usepackage{subfig}
\usepackage[hidelinks]{hyperref}
\hypersetup{
    pdftitle={SeisFlow: A Reusable Generative-Prior Framework for Unified Seismic Processing},
    pdfauthor={Hao Zhang, Shijun Cheng, Tariq Alkhalifah}
}

\title{SeisFlow: A Reusable Generative-Prior Framework for Unified Seismic Processing}
\author{%
  Hao Zhang \\
  King Abdullah University of Science and Technology \\
  \texttt{hao.zhang.1@kaust.edu.sa} \\
  \And
  Shijun Cheng \\
  King Abdullah University of Science and Technology \\
  \texttt{shijun.cheng@kaust.edu.sa} \\
  \And
  Tariq Alkhalifah \\
  King Abdullah University of Science and Technology \\
  \texttt{tariq.alkhalifah@kaust.edu.sa} \\
}
\date{}

\begin{document}
\maketitle

\begin{abstract}
Seismic processing includes a wide range of tasks, including data reconstruction, denoising, bandwidth extension, and wavefield separation, yet existing learning-based approaches are typically designed and trained for individual processing objectives. We propose SeisFlow, a reusable generative-prior framework that formulates these tasks as a common inverse problem: recovering an ideal, clean, broadband seismic wavefield from task-specific observations. SeisFlow learns a single Flow Matching prior from clean, full-band, and complete physics-based synthetic seismic wavefields and adapts this prior to different processing objectives through inference-time observation operators, without task-specific retraining. To incorporate measurement information into the generative process, we introduce Jacobian-based measurement guidance, which propagates observation constraints through the learned generative mapping and enables localized or ambiguous measurements to influence the evolving wavefield beyond their direct observation locations. We demonstrate the same pretrained model on five seismic-processing tasks: interpolation, low-frequency extrapolation, denoising, ground-roll attenuation, and diffraction separation. Experiments include extremely sparse-observation and severe-contamination cases, as well as transfer to four previously unseen synthetic datasets and four field datasets without task- or dataset-specific retraining. The results show that the learned prior can provide meaningful structural information when the observations are highly incomplete, contaminated, or mixed, while remaining transferable across diverse seismic datasets. Failure under extremely sparse field observations further highlights the importance of prior coverage and observation information. SeisFlow provides a prototype for a scalable seismic generative foundation model in which a broadly learned seismic prior is trained once and adapted to diverse processing tasks and observations at inference time.
\end{abstract}
\section{Introduction}

Seismic exploration relies on seismic data for subsurface imaging, inversion, and geological interpretation. In practice, the recorded wavefield is often imperfect because of coherent \cite{bekara2009random} and random \cite{chen2015random} noise, incomplete acquisition \cite{naghizadeh2012seismic}, and limited bandwidth \cite{ten2013broadband}. In addition, different wavefield components may be superimposed in the recorded data, making it difficult to isolate physically meaningful signals such as diffractions \cite{landa2012seismic} and P/S waves \cite{dankbaar1985separation}. These challenges motivate diverse processing tasks, including interpolation, low-frequency extrapolation, denoising, ground-roll attenuation, and wavefield separation. Despite their different objectives, these tasks share a common goal: recovering a physically plausible, clean, and broadband seismic wavefield from imperfect observations.

Traditional seismic-processing methods have been developed using a wide range of transform-domain representations, including Fourier \cite{naghizadeh2011seismic}, Radon \cite{wang2010seismic}, curvelet \cite{herrmann2008curvelet}, and seislet transforms \cite{fomel2010seislet}, as well as predictive filtering \cite{verschuur1992adaptive} and physics-driven approaches \cite{wapenaar2012deblending,wang2026plugandplay,wang2026mdd_swd}. While effective, they typically require manually designed representations, parameters, or physical assumptions that must be adapted to different problems and datasets. Deep-learning methods have substantially advanced seismic processing~\cite{yu2019deep,wang2019deep,li2021deep,harsuko2022storseismic,durall2023deep}, but most retain this task-specific paradigm ~\cite{wang2026seisrdt,sun2026real,park2026deep,harikumar2026machine}, requiring dedicated architectures, training data, and retraining. Moreover, supervised methods require paired imperfect--clean data~\cite{liu2026seismic,ma2025irregularly}, while clean broadband ground truth is generally unavailable for field observations. Conditional diffusion models have addressed tasks such as diffraction separation, super resolution, and ground-roll attenuation denoising~\cite{zhang2024conditional,zhang2024seisresodiff,li2024conditional}, but these approaches primarily learn task-specific conditional mappings.

Recent studies have begun to explore reusable generative priors for seismic problems, building on the broader use of score-based and diffusion generative models for solving inverse problems \cite{song2021solving,chung2022diffusion}. Meng et al. \cite{meng2025unsupervised} demonstrated that a single unconditional score-based generative model can address multiple seismic inverse problems, including denoising, interpolation, and compressed sensing, through task-specific observation operators. Ravasi \cite{ravasi2025geophysical} further investigated measurement-guided diffusion for seismic interpolation and post-stack inversion, comparing DPS\cite{chung2022diffusion} and PGDM\cite{song2023pseudoinverse} and examining the role of the denoiser Jacobian in propagating measurement information. Cheng et al. \cite{cheng2025generative} proposed GSFM, a unified generative diffusion framework for denoising, interpolation, low-frequency extrapolation, and coherent-noise attenuation, with task-specific fine-tuning used to adapt the pretrained model to processing objectives and field data. These studies establish important foundations for reusable seismic priors, measurement-guided inference, and unified generative processing.

However, three important questions remain open. First, it remains unclear how effectively measurement information can exploit a learned generative prior under highly sparse or intrinsically ambiguous observations. Second, existing unified generative frameworks have focused primarily on reconstruction-oriented tasks or rely on task-specific adaptation, leaving open whether a single fixed prior can address fundamentally different objectives, including wavefield separation, solely through inference-time observation operators. Third, whether a prior learned exclusively from clean, complete, broadband synthetic wavefields can transfer to substantially different synthetic and field datasets without task- or dataset-specific retraining remains unclear.

\begingroup\emergencystretch=3em
To address these questions, we propose \textbf{SeisFlow}, a unified seismic-processing framework built around a single task-unconditional, domain-conditioned generative prior of clean, complete, broadband seismic wavefields. Rather than learning separate degradation-to-clean mappings, SeisFlow learns the distribution of physically plausible clean seismic wavefields from physics-based synthetic simulations and introduces task-specific information only through an observation operator at inference time. We implement the prior using Flow Matching (FM)\cite{lipman2022flow}, which learns a continuous-time velocity field that transports a simple reference distribution toward the target seismic-data distribution and enables deterministic generative inference~\cite{esser2024scaling,ma2024sit,schusterbauer2025diff2flow}. Observational constraints are incorporated through Jacobian-based measurement guidance, where the observation-consistency loss is backpropagated through the observation operator and the learned generative mapping to the latent variables. In this way, measurement information modifies the generative trajectory while the pretrained clean-seismic prior remains fixed.
\par\endgroup

A key capability of SeisFlow is to exploit the Jacobian of the generative mapping to propagate measurement constraints through the learned seismic prior. Rather than applying the observation gradient only to the current generative state, the Jacobian maps localized or ambiguous measurements into structured, spatially extended updates consistent with the learned wavefield distribution. This is particularly important for wavefield separation, where the identity observation contains both desired and undesired components: the Jacobian allows the mixed observation to constrain the generated wavefield while the learned prior guides the solution toward physically plausible component structures. This Jacobian also enables extremely sparse observations, from a single pixel or 50 pixels to a single trace, to guide the generation of complete and physically plausible shot gathers.

Using this formulation, we demonstrate the reusability of the same pretrained prior across five seismic-processing tasks: seismic interpolation, low-frequency extrapolation, denoising, ground-roll attenuation, and diffraction separation. Interpolation and low-frequency extrapolation are formulated as reconstruction problems through spatial-sampling and high-pass observation operators, respectively, whereas denoising, ground-roll attenuation, and diffraction separation use an identity operator to represent observations containing both desired and undesired components. Thus, SeisFlow extends the role of a generative prior from reconstructing missing information to identifying plausible seismic structures within mixed wavefields.

The choice of physics-based synthetic data follows from the fundamental goal of seismic processing: recovering an ideal wavefield that is physically plausible and consistent with observations. Physics-based simulations provide clean, complete, and broadband wavefields with controlled subsurface models and acquisition conditions, enabling SeisFlow to learn a broad prior by varying geological and forward-modeling parameters. This directly avoids the need for task-specific degraded--clean field pairs, whose ideal counterparts are generally unavailable.

The fixed synthetic-trained prior further provides a stringent test of transferability. We therefore apply the same pretrained model, without task- or dataset-specific retraining, to four previously unseen synthetic datasets and four field datasets spanning diverse geological and acquisition conditions. Successful transfer across these datasets indicates that the learned prior captures transferable seismic-wavefield structure rather than dataset-specific statistics, demonstrating its potential as a reusable representation for unseen seismic observations.

Overall, SeisFlow establishes a reusable generative-prior paradigm in which a single ideal-seismic prior is adapted to diverse processing objectives through inference-time observation guidance. Its performance under extreme cases also highlights the importance of prior coverage and expressive capacity, motivating broader and more diverse training distributions. The same formulation can naturally extend to other wavefield-separation problems, including multiple removal, deblending, P--S separation, and upgoing--downgoing separation. More broadly, successful transfer from synthetic training to diverse unseen synthetic and field data suggests a path toward scaling this paradigm with increasingly large and diverse synthetic datasets. SeisFlow thus serves as a prototype for a future seismic generative foundation model, where a broadly learned seismic prior is trained once and adapted to diverse tasks and observations at inference time.

The main contributions of this study are summarized as follows:

\begin{itemize}

\begingroup\emergencystretch=3em
\item \textbf{Reusable generative prior.} We establish \textbf{SeisFlow}, a unified seismic-processing framework in which a single task-unconditional, domain-conditioned generative, FM model provides a common solution space for diverse processing objectives.
\par\endgroup

\item \textbf{Jacobian-based measurement guidance.} We demonstrate that propagating measurement constraints through the learned generative mapping enables more effective use of the learned prior under ambiguous and severely underconstrained observations.

\item \textbf{Unified multi-task processing.} We demonstrate that the same pretrained prior can address five fundamentally different processing tasks---seismic interpolation, low-frequency extrapolation, denoising, ground-roll attenuation, and diffraction separation---through task-specific observation operators.

\item \textbf{Cross-dataset transfer without retraining.} We demonstrate that a clean-seismic prior learned exclusively from physics-based synthetic wavefields can be transferred to previously unseen synthetic and field observations without task-specific or dataset-specific retraining.

\end{itemize}

\section{Methodology}
\label{ref:methodology}
\label{sec:methodology}
\begin{figure*}[htpb!]
    \centering

    \subfloat[]{
        \includegraphics[width=0.95\textwidth]{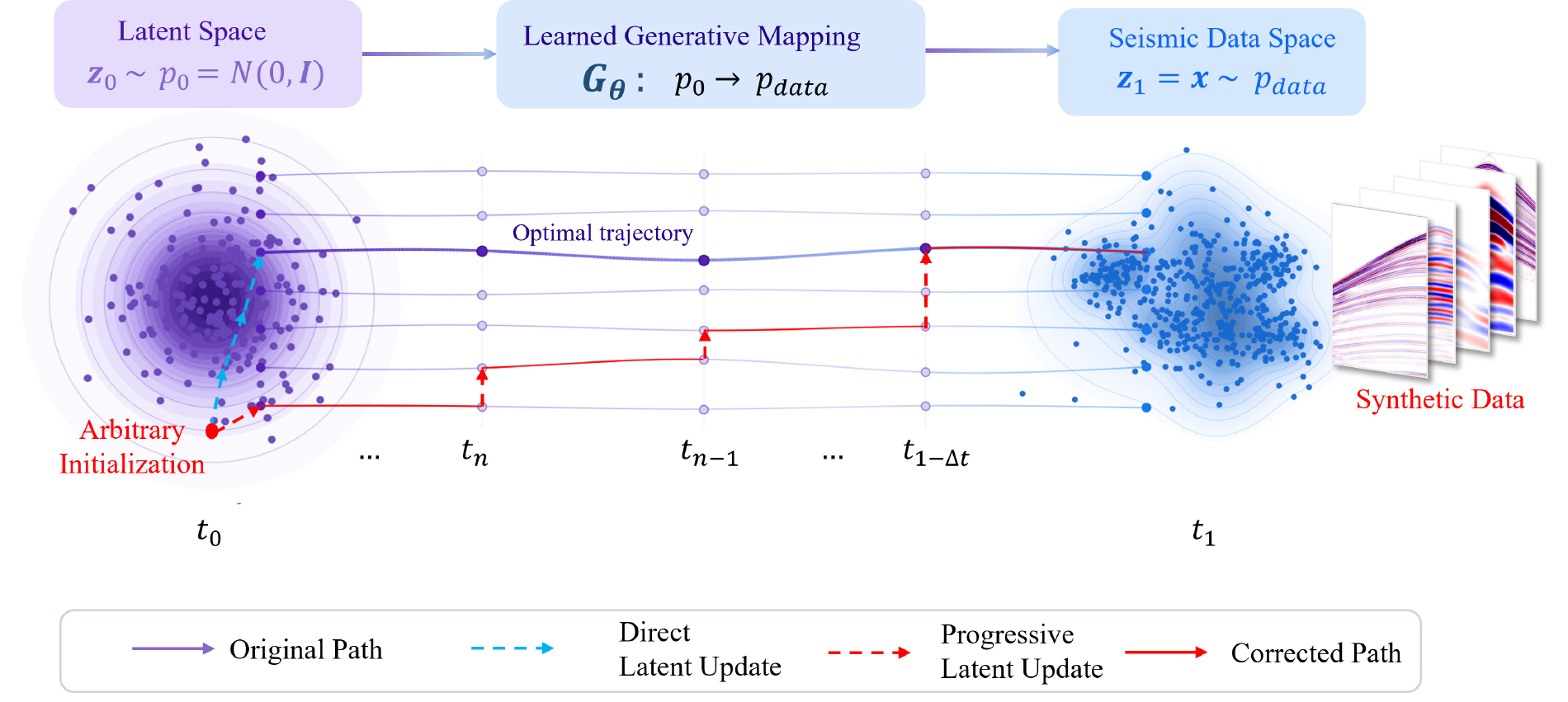}
        \label{fig:seisflow_mapping}
    }\\

    \subfloat[]{
        \includegraphics[width=0.95\textwidth]{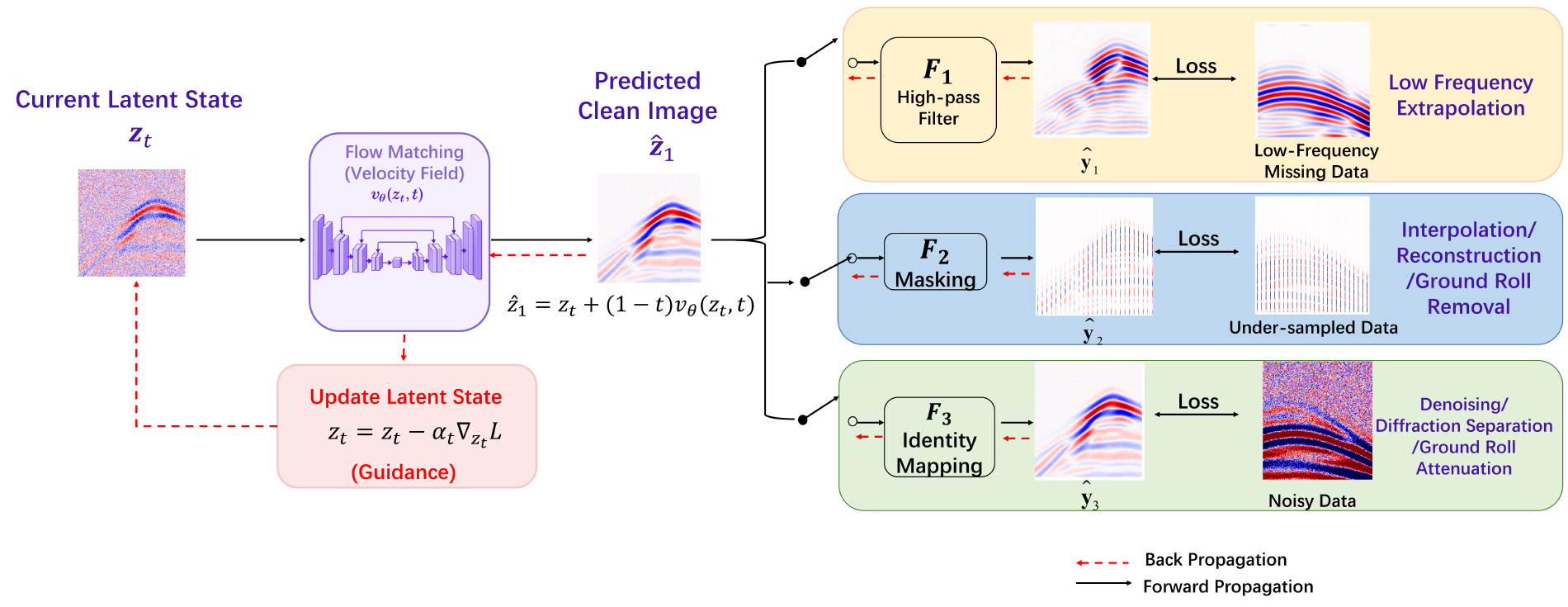}
        \label{fig:seisflow_guidance}
    }

    \caption{\textbf{Conceptual overview of SeisFlow.} (a) FM learns a continuous generative mapping $G_{\theta}:p_0\rightarrow p_{\mathrm{data}}$ from a simple base distribution to clean, complete, and broadband seismic wavefields, thereby establishing a reusable clean-seismic prior. Different latent initializations are transported through the learned velocity field $\mathbf{v}_{\theta}(\mathbf{z}_t,t)$ along different trajectories toward the seismic-data distribution. (b) During inference, SeisFlow progressively incorporates measurement guidance into the generative trajectory. At each intermediate latent state $\mathbf{z}_t$, a terminal wavefield $\hat{\mathbf{z}}_1$ is estimated using the learned FM velocity field and passed through a task-specific observation operator $\mathcal{F}$ to produce a synthetic observation. The discrepancy between the synthetic and observed data defines an observation- consistency loss. Its gradient is propagated through the local Jacobian of the generative mapping to update the current latent state, thereby progressively steering the generation toward an observation-consistent solution while remaining constrained by the learned seismic prior. Different seismic-processing tasks are accommodated by changing the observation operator $\mathcal{F}$, while the learned prior and Jacobian-based measurement-guidance procedure remain unchanged.}
    \label{fig:seisflow_framework}
\end{figure*}

\subsection[Reformulating Seismic Processing as an Operator-Defined Inverse Problem]{Reformulating Seismic Processing as an Operator-Defined Inverse Problem}

As established in the introduction, the diverse objectives of seismic processing can be unified by considering the recovery of a common target: an ideal, clean, and broadband seismic wavefield. What distinguishes individual processing tasks is not the target itself, but the way in which this target is observed or degraded. We therefore formulate seismic processing as an inverse problem in which an observation operator $\mathcal{F}: \mathbb{R}^{D} \rightarrow \mathbb{R}^{d}$ maps the ideal wavefield $\mathbf{x} \in \mathbb{R}^{D}$ to the available data $\mathbf{y} \in \mathbb{R}^{d}$:

\begin{equation}
    \mathbf{y}
    =
    \mathcal{F}(\mathbf{x})
    + \mathbf{n},
    \label{eq:forward_model}
\end{equation}
where $\mathbf{n} \in \mathbb{R}^{d}$  represents observation noise or modeling error. Different seismic processing tasks correspond to different forward operators, while $\mathbf{x}$ consistently represents the ideal seismic wavefield. The objective is therefore to recover $\mathbf{x}$ from the observed data $\mathbf{y}$ using the corresponding operator $\mathcal{F}$.

A direct approach to solving this inverse problem is to optimize the unknown seismic wavefield in the data domain,

\begin{equation}
    \mathbf{x}^{*}
    =
    \arg\min_{\mathbf{x}}
    \mathcal{L}_{\mathrm{obs}}
    \left(
        \mathcal{F}(\mathbf{x}),
        \mathbf{y}
    \right),
    \label{eq:direct_inverse}
\end{equation}
where $\mathcal{L}_{\mathrm{obs}}$ measures the discrepancy between the predicted and observed data. This optimization can, in principle, be solved using gradient descent,

\begin{equation}
    \mathbf{x}^{k+1}
    =
    \mathbf{x}^{k}
    -
    \eta_k
    \nabla_{\mathbf{x}}
    \mathcal{L}_{\mathrm{obs}},
    \label{eq:pixel_gd}
\end{equation}
where $\eta_k$ denotes the optimization step size. However, direct optimization in the seismic-data domain is generally under-constrained because the observation operator does not necessarily provide information about unobserved or undesired components of the wavefield. A conventional way to incorporate prior information into an under-constrained inverse problem is to introduce an explicit regularization term,

\begin{equation}
    \mathbf{x}^{*}
    =
    \arg\min_{\mathbf{x}}
    \left[
        \mathcal{L}_{\mathrm{obs}}
        \left(
            \mathcal{F}(\mathbf{x}),
            \mathbf{y}
        \right)
        +
        \lambda
        \mathcal{R}(\mathbf{x})
    \right],
    \label{eq:regularized_inverse}
\end{equation}
where $\mathcal{R}(\mathbf{x})$ represents prior knowledge about plausible seismic wavefields. Instead of explicitly adding such prior information as a hand-designed regularizer, a learned generative model provides a different way to constrain the inverse problem: the unknown seismic wavefield can be reparameterized through a latent variable, as illustrated in Fig.~\ref{fig:seisflow_framework}(a),

\begin{equation}
    \mathbf{x}
    =
    G_{\theta}(\mathbf{z}),
    \label{eq:generative_reparameterization}
\end{equation}
where $\mathbf{z}$ is a latent variable and $G_{\theta}$ is a pretrained generative mapping trained on clean seismic wavefields. Substituting Eq.~\eqref{eq:generative_reparameterization} into the original inverse problem gives

\begin{equation}
    \mathbf{z}^{*}
    =
    \arg\min_{\mathbf{z}}
    \mathcal{L}_{\mathrm{obs}}
    \left(
        \mathcal{F}
        \left(
            G_{\theta}(\mathbf{z})
        \right),
        \mathbf{y}
    \right).
    \label{eq:latent_inverse}
\end{equation}
This reparameterization changes the optimization variable from the seismic wavefield $\mathbf{x}$ to a latent variable $\mathbf{z}$, while preserving the original observation-consistency objective. The key difference from direct optimization in the seismic-data domain is that $\mathbf{z}$ is not an unconstrained representation of the wavefield. Through the learned mapping $\mathbf{x}=G_{\theta}(\mathbf{z})$, each $\mathbf{z}$ corresponds to a seismic realization represented by the learned generative prior. Therefore, updating $\mathbf{z}$ changes the corresponding wavefield while keeping the solution within the space represented by the learned prior.

\subsection[SeisFlow: FM as an Unconditional Clean-Seismic Prior]{SeisFlow: FM as an Unconditional Clean-Seismic Prior}

We develop SeisFlow by parameterizing the learned seismic prior with a FM model, as illustrated in Fig.~\ref{fig:seisflow_framework}(a). FM learns a deterministic continuous transport that maps a simple base distribution $p_0$, such as a Gaussian noise distribution, to the target data distribution $p_{\mathrm{data}}$, represented here by clean, complete, and broadband seismic wavefield (common-shot or common-offset gathers in our case). Let $\mathbf{z}_0 \sim p_0$ denote a sample from the base noise distribution and $\mathbf{z}_1 \sim p_{\mathrm{data}}$ denote the corresponding shot gather at the end of the transport trajectory. The evolution of the transport state $\mathbf{z}_t$ is described by~\cite{lipman2022flow}

\begin{equation}
    \frac{d\mathbf{z}_t}{dt}
    =
    \mathbf{v}_{\theta}(\mathbf{z}_t,t),
    \qquad t\in[0,1],
    \label{eq:fm_ode}
\end{equation}
where $\mathbf{v}_{\theta}$ is the time-dependent velocity field learned by the FM model. The model is trained by minimizing

\begin{equation}
    \mathcal{L}_{\mathrm{FM}}(\theta)
    =
    \mathbb{E}_{\mathbf{z}_t,t}
    \left[
        \left\|
            \mathbf{v}_{\theta}(\mathbf{z}_t,t)
            -
            \mathbf{v}^{*}(\mathbf{z}_t,t)
        \right\|_2^2
    \right].
    \label{eq:fm_loss}
\end{equation}

Using a linear interpolation path,

\begin{equation}
    \mathbf{z}_t
    =
    (1-t)\mathbf{z}_0
    +
    t\mathbf{z}_1,
    \label{eq:fm_path}
\end{equation}
the corresponding target velocity is

\begin{equation}
    \mathbf{v}^{*}
    =
    \mathbf{z}_1-\mathbf{z}_0.
    \label{eq:fm_velocity}
\end{equation}
After training, the learned velocity field transports an initial noise sample $\mathbf{z}_0 \sim p_0$ at $t=0$ toward a sample $\mathbf{z}_1 \sim p_{\mathrm{data}}$ at $t=1$ by integrating the learned FM ODE. Using a uniform discretization $t_n=n\Delta t$ with $\Delta t=1/N$, the trajectory is approximated by
\begin{equation}
    \mathbf{z}_{t_{n+1}}
    =
    \mathbf{z}_{t_n}
    +
    \mathbf{v}_{\theta}(\mathbf{z}_{t_n},t_n)\Delta t,
    \qquad n=0,\ldots,N-1.
    \label{eq:fm_reverse_step}
\end{equation}
Thus, the generative trajectory proceeds naturally from the noise distribution at $t=0$ to the learned seismic-wavefield distribution at $t=1$. By repeatedly applying Eq.~\eqref{eq:fm_reverse_step} from $t=0$ to $t=1$, the learned transport  maps the simple noise distribution $p_{\mathrm{noise}}$ to the data distribution $p_{\mathrm{data}}$, which can be expressed as
\begin{equation}
    \mathbf{z}_0 \sim p_{\mathrm{noise}}
    \xrightarrow{\quad G_{\theta}\quad}
    \mathbf{x} \equiv \mathbf{z}_1 \sim p_{\mathrm{data}}.
    \label{eq:distribution_mapping}
\end{equation}
where $G_{\theta}$ denotes the complete generative process that consists of the individual FM transport step,

\begin{equation}
G_\theta
=
\Phi_{t_{N}}
\circ
\cdots
\circ
\Phi_{t_2}
\circ
\Phi_{t_1},
    \label{eq:fm_composition}
\end{equation}

\begin{equation}
    \Phi_{t_n}(\mathbf{z}_{t_n})
    =
    \mathbf{z}_{t_n}
    +
    \mathbf{v}_{\theta}
    \left(
        \mathbf{z}_{t_n},t_n
    \right)
    \Delta t.
    \label{eq:fm_step_mapping}
\end{equation}
This learned mapping is conceptually illustrated in Fig.~\ref{fig:seisflow_framework}(a).
\subsection{Jacobian-Based Measurement Guidance}

With the generative mapping established, the original seismic inverse problem can be reformulated as an optimization over the initial noise variable $\mathbf{z}_0$, as illustrated conceptually in Fig.~\ref{fig:seisflow_framework}(b):
\begin{equation}
    \mathbf{z}_0^{*}
    =
    \arg\min_{\mathbf{z}_0}
    \mathcal{L}_{\mathrm{obs}}
    \left(
        \mathcal{F}
        \left(
            G_{\theta}(\mathbf{z}_0)
        \right),
        \mathbf{y}
    \right).
    \label{eq:latent_inverse_full}
\end{equation}
This formulation constrains the solution within the space of seismic shot gathers represented by the learned generative prior. However, optimizing the initial noise variable $\mathbf{z}_0$ requires backpropagation through the complete FM generation trajectory. Since $G_{\theta}$ consists of $N$ sequential FM steps, the gradient with respect to $\mathbf{z}_0$ is obtained through the accumulated Jacobian of the complete generative trajectory:

\begin{equation}
\frac{\partial \mathcal{L}_{\mathrm{obs}}}
     {\partial \mathbf{z}_0}
=
\frac{\partial \mathbf{z}_1}
     {\partial \mathbf{z}_0}
\frac{\partial \mathcal{L}_{\mathrm{obs}}}
     {\partial \mathbf{z}_1}
=
\left[
    \prod_{i=0}^{N-1}
    \frac{\partial \mathbf{z}_{t_{i+1}}}
         {\partial \mathbf{z}_{t_i}}
\right]
\frac{\partial \mathcal{L}_{\mathrm{obs}}}
     {\partial \mathbf{z}_1}.
  \label{eq:accumulated_gradient}
\end{equation}
Thus, direct optimization of $\mathbf{z}_0$ already implicitly accounts for the Jacobians of the individual generative steps through their product. However, each gradient evaluation requires backpropagation through the complete generation trajectory and retention of its intermediate states, resulting in substantial computational and memory costs.

To address this limitation, SeisFlow progressively incorporates the observation constraint into the latent trajectory as generation proceeds from $t=0$ to $t=1$, as illustrated in Fig.~\ref{fig:seisflow_framework}(b). At an intermediate timestep, the current latent state $\mathbf{z}_t$ does not yet represent the final clean seismic wavefield. We therefore first estimate the corresponding terminal state (or clean image) from $\mathbf{z}_t$ using the FM velocity field:
\begin{equation}
    \hat{\mathbf{z}}_1
    =
    \mathbf{z}_t
    +
    (1-t)\,
    \mathbf{v}_{\theta}
    \left(
        \mathbf{z}_t,t
    \right).
    \label{eq:10}
\end{equation}
The predicted terminal wavefield is then passed through the task-specific observation operator to obtain a synthetic observation,
\begin{equation}
    \hat{\mathbf{y}}
    =
    \mathcal{F}
    \left(
        \hat{\mathbf{z}}_1
    \right),
    \label{eq:11}
\end{equation}
which is compared with the observed seismic data $\mathbf{y}$ using the observation-consistency loss
\begin{equation}
    \mathcal{L}
    =
    \frac{1}{2}
    \left\|
        \hat{\mathbf{y}}-\mathbf{y}
    \right\|_2^2.
    \label{eq:12}
\end{equation}
The measurement constraint is then propagated to the current latent state, which is updated according to
\begin{equation}
    \mathbf{z}_t
    \leftarrow
    \mathbf{z}_t
    -
    \alpha_t
    \nabla_{\mathbf{z}_t}
    \mathcal{L},
    \label{eq:13}
\end{equation}
where $\alpha_t$ controls the strength of the latent optimization. Using Eq.~\eqref{eq:10}, the gradient can be expressed through the local Jacobian of the generative mapping:
\begin{equation}
    \nabla_{\mathbf{z}_t}\mathcal{L}
    =
    \frac{\partial \mathcal{L}}
         {\partial \hat{\mathbf{z}}_1}
    \left[
        \mathbf{I}
        +
        (1-t)
        \frac{\partial
        \mathbf{v}_{\theta}
        (\mathbf{z}_t,t)}
        {\partial \mathbf{z}_t}
    \right],
    \label{eq:14}
\end{equation}
where $\mathbf{I}$ is the identity matrix. Eq.~\eqref{eq:14} explicitly identifies the role of  the Jacobian mediating measurement guidance at each generation step. Rather than relying on the accumulated Jacobian of the complete generation trajectory, SeisFlow uses the local Jacobian to progressively propagate measurement information into the latent state. The learned generative prior therefore actively mediates how the observation constraint influences the evolving solution.

This optimization is performed progressively at every FM timestep. As generation proceeds, the latent state is repeatedly updated according to the current observation consistency, while the FM  dynamics continuously constrain the solution within the learned distribution of plausible clean seismic wavefields. In this way, SeisFlow replaces full-trajectory backpropagation from the initial noise variable with progressive Jacobian-based measurement guidance throughout the generative process.

\subsection{Task-Specific Forward Operators}

With the learned generative prior and the observation-guided latent optimization established in the previous sections, the same inference procedure can be applied to different seismic processing tasks, as illustrated by the switchable forward operators in Fig.~\ref{fig:seisflow_framework}(b). The only task-dependent component is the forward operator $\mathcal{F}$, which specifies how information from the target seismic wavefield is represented in the available observations. By changing $\mathcal{F}$ while keeping the learned prior and latent-guidance mechanism unchanged, different seismic processing problems can be formulated within the same inverse-problem framework. We consider seismic interpolation and reconstruction, low-frequency extrapolation, and wavefield-separation problems, including ground-roll attenuation and diffraction separation.

\subsubsection{Interpolation and Reconstruction}

Seismic interpolation and reconstruction arise when the spatial sampling of the acquired seismic data is insufficient, for example, because of large receiver spacing, missing traces, or irregular acquisition geometry. In this case, the observed data can be regarded as an incompletely sampled version of the underlying complete seismic wavefield. The acquisition process can therefore be represented by a binary masking operator that preserves the observed samples and removes the unobserved samples.

Let $\mathbf{x}$ denote the complete seismic wavefield and let $M$ denote the corresponding binary acquisition mask. The mask is defined element-wise as
\begin{equation}
    M_{ii}
    =
    \begin{cases}
        1, & \text{if the } i\text{-th sample is observed},\\
        0, & \text{if the } i\text{-th sample is missing}.
    \end{cases}
    \label{eq:mask_definition}
\end{equation}
The corresponding forward operator is
\begin{equation}
    \mathbf{y}
    =
    \mathcal{F}_{\mathrm{int}}(\mathbf{x})
    =
    M\mathbf{x},
    \label{eq:interpolation_operator}
\end{equation}
where $\mathbf{y}$ denotes the observed incomplete seismic data. For regular interpolation, the mask follows a regular spatial sampling pattern, whereas irregular reconstruction can be represented by a mask corresponding to the actual acquisition geometry.

\subsubsection{Low-Frequency Extrapolation}

Low-frequency extrapolation arises when the recorded seismic data lack low-frequency components, for example, because of instrumental limitations or noise contamination. To formulate low-frequency extrapolation within the unified inverse-problem framework, we introduce a high-pass observation operator that explicitly represents the available high-frequency content while removing the low-frequency components to be recovered. The cutoff frequency can be determined from the frequency spectrum of the observed seismic data.

The high-pass filtering operator is defined in the frequency domain as
\begin{equation}
    H(f)
    =
    \begin{cases}
        0, & |f| < f_c,\\
        1, & |f| \geq f_c,
    \end{cases}
    \label{eq:highpass_operator}
\end{equation}
where $f_c$ denotes the cutoff frequency. The corresponding observation operator is
\begin{equation}
    \mathbf{y}
    =
    \mathcal{F}_{\mathrm{LF}}(\mathbf{x})
    =
    \mathcal{T}^{-1}
    \left[
        H(f)
        \mathcal{T}(\mathbf{x})
    \right],
    \label{eq:lf_operator}
\end{equation}
where $\mathcal{T}$ and $\mathcal{T}^{-1}$ denote the Fourier and inverse Fourier transform, respectively. Under this formulation, the observed high-frequency components are enforced through data consistency, while the missing low-frequency components are recovered by the learned broadband seismic prior.

\subsubsection{Wavefield Separation}

Wavefield-separation problems differ from interpolation and low-frequency extrapolation because the observed data contain both desired and additional wavefield components. In general,
\begin{equation}
    \mathbf{y}
    =
    \mathbf{x}
    +
    \mathbf{s},
    \label{eq:wavefield_mixing}
\end{equation}
where $\mathbf{x}$ denotes the desired seismic wavefield and $\mathbf{s}$ denotes an additional component, such as coherent noise, ground roll, or diffraction energy.

Unlike interpolation and low-frequency extrapolation, the additional component $\mathbf{s}$ is generally unknown, and its formation cannot be described by a known deterministic operator acting only on the desired wavefield $\mathbf{x}$. We therefore use the identity mapping as a degenerate observation formulation,
\begin{equation}
    \mathbf{y}
    =
    \mathcal{F}_{\mathrm{WS}}(\mathbf{x})
    \approx
    \mathbf{x}.
    \label{eq:wavefield_separation_operator}
\end{equation}

Under this formulation, the observation provides data consistency but does not explicitly specify which components should be retained or removed. Consequently, resolving the separation ambiguity relies more strongly on the learned seismic prior to identify a structurally plausible wavefield within the observed mixture. The effect of observation-guided optimization and its stopping point on the trade-off between observation consistency and prior adherence is investigated in the subsequent experiments.

\subsection{Inference Algorithm}

The overall inference procedure of SeisFlow is summarized in Algorithm~\ref{alg:seisflow_inference}.

\begin{algorithm}
\caption{Inference Stage for SeisFlow}
\label{alg:seisflow_inference}
\begin{algorithmic}[1]

\Require Pre-trained FM network $\mathbf{v}_{\theta}$,
number of FM steps $N$, observation $\mathbf{y}$,
observation operator $\mathcal{F}$, initial noise
$\mathbf{z}_0 \sim \mathcal{N}(\mathbf{0},\mathbf{I})$,
starting step $s_t$, initial guidance step size $\alpha_0$,
decay exponent $\gamma$

\Ensure Reconstructed seismic wavefield $\mathbf{x}_1$

\State $\Delta t \gets 1/N$
\State $t_s \gets s_t\Delta t$
\State $\mathbf{z}_{t_s}
\gets
t_s\mathbf{y}+(1-t_s)\mathbf{z}_0$
\Comment{Initialize latent state}

\For{$s=s_t$ to $N-1$}

    \State $t \gets s\Delta t$

    \State $\mathbf{v}
    \gets
    \mathbf{v}_{\theta}(\mathbf{z}_t,t)$
    \Comment{Evaluate FM velocity field}

    \State $\hat{\mathbf{z}}_1
    \gets
    \mathbf{z}_t+(1-t)\mathbf{v}$
    \Comment{Predict terminal wavefield}

    \State $\hat{\mathbf{y}}
    \gets
    \mathcal{F}(\hat{\mathbf{z}}_1)$
    \Comment{Apply observation operator}

    \State $\mathcal{L}
    \gets
    \frac{1}{2}
    \left\|
    \hat{\mathbf{y}}-\mathbf{y}
    \right\|_2^2$
    \Comment{Compute observation loss}

    \State $\mathbf{g}_t
    \gets
    \nabla_{\mathbf{z}_t}
    \mathcal{L}$
    \Comment{Compute Jacobian-based guidance}

    \State $\alpha_t
    \gets
    \alpha_0
    \left(
    \frac{N-s}{N}
    \right)^{\gamma}$
    \Comment{Decay guidance step size}

    \State $\mathbf{z}_t
    \gets
    \mathbf{z}_t-\alpha_t\mathbf{g}_t$
    \Comment{Update latent state}

    \State $\mathbf{z}_{t+\Delta t}
    \gets
    \mathbf{z}_t+\mathbf{v}\Delta t$
    \Comment{Advance FM trajectory}

\EndFor

\State $\mathbf{x}_1\gets\mathbf{z}_1$
\State \Return $\mathbf{x}_1$

\end{algorithmic}
\end{algorithm}
\section{Experimental Setup}
This section describes the training and evaluation setup of SeisFlow, including the construction of the synthetic training datasets, generative-model training, inference settings, evaluation datasets, and quantitative metrics.
\subsection{Training Dataset}

As introduced earlier, SeisFlow learns a prior from clean, full-band synthetic seismic data. Here, \textit{clean} refers to wavefields without processing-specific degradations, such as random noise, ground roll, missing traces, or artificial frequency-band removal, while physical wavefield components generated by forward modeling are retained. \textit{Full-band} denotes the complete modeled frequency content within the simulation bandwidth. The training objective is therefore to learn the distribution of plausible clean seismic wavefields rather than task-specific degradations. The diversity of the training data is consequently critical to the coverage of the learned prior. In this study, the considered seismic processing tasks involve two seismic data domains: common-shot gathers and common-offset gathers. Most processing tasks, including interpolation, reconstruction, low-frequency extrapolation, denoising, and ground-roll attenuation, are performed on common-shot gathers. Diffraction separation is performed on common-offset gathers, where reflection and diffraction wavefields exhibit distinct characteristics that facilitate their separation.

\begingroup\emergencystretch=3em
For the common-shot domain, seismic data are generated using finite-difference forward modeling. Given a velocity model, source configuration, source wavelet, and receiver geometry, the acoustic wave equation is solved to simulate wave propagation. We restrict the training data to acoustic wavefields and introduce diversity by varying velocity models, source characteristics, and acquisition configurations. The resulting dataset contains wavefields with diverse reflection patterns and propagation characteristics. The simulation parameters and data-generation procedures are summarized in Appendix Table~\ref{tab:training_data_shotgathers}, with representative examples shown in Appendix~Figure~\ref{fig:shotgather_training_samples}.
\par\endgroup

For the common-offset domain, the objective is to learn reflection wavefields that can be used for diffraction separation. Reflectivity models are convolved with seismic wavelets to generate common-offset reflection wavefields following \cite{zhang2024conditional}. The reflectivity models contain continuous layered structures with randomly generated layer numbers and shapes, while the dominant wavelet frequency is also varied to increase data diversity. The resulting dataset contains 5,000 samples of size $256\times256$. Representative examples are shown in Appendix~Figure~\ref{fig:common_offset_training_samples}.

The simulated shot gathers may contain extremely strong direct-wave energy, which can dominate the amplitude distribution of the wavefield. To reduce this dominance during prior learning, the shot gathers are first amplitude-clipped at 98\% of their maximum amplitude. The shot gathers are then randomly cropped and resampled to a uniform spatial size of $256\times256$ for training. Finally, each cropped shot gather is individually normalized by its maximum absolute amplitude.

\begingroup\emergencystretch=3em
\subsection{Generative Model and Training}
The clean seismic wavefields described above are used to train a domain-conditioned FM model that learns the underlying distributions of the two seismic-data domains. The conditioning distinguishes common-shot and common-offset wavefield distributions, while no processing-task condition is introduced. The model uses the publicly available U-Net architecture from Stable Diffusion \cite{rombach2022high} as the backbone network. The model uses a domain condition to distinguish common-shot and common-offset wavefield distributions, with an input size of $256\times256$ for both domains. This domain distinction is particularly important for wavefield separation, where the observation operator is approximated by the identity and the separation therefore relies strongly on the learned prior.
\par\endgroup

The model is trained for 300 epochs using the Adam optimizer with an initial learning rate of $5\times10^{-5}$ and a batch size of 1. Training is distributed across eight NVIDIA V100 GPUs. After training, the FM model represents the learned priors of the two seismic domains, namely, the common-shot and common-offset wavefield distributions. Given the corresponding class condition, plausible seismic wavefields can be generated by following the sampling process described in Eq.~\eqref{eq:fm_reverse_step}. These samples directly characterize the learned seismic priors. Representative samples from the learned common-shot and common-offset priors are shown in Appendix~Figures~\ref{fig:shotgather_prior_generations} and~\ref{fig:common_offset_prior_generations}, respectively.

\begingroup\emergencystretch=3em
\subsection{Inference Settings, Evaluation Datasets, and Metrics}
The inference process is controlled by the number of ODE steps, starting timestep, initial guidance step size, and decay factor. Task-specific settings are used to account for the different characteristics of each processing problem and are summarized in Appendix~Table~\ref{tab:inference_settings}. For all experiments, the initial noise is sampled from a standard Gaussian distribution using a fixed random seed of 2 for reproducibility.
\par\endgroup

To evaluate generalization, we consider both unseen synthetic and field seismic datasets across the five processing tasks. The synthetic datasets use velocity models outside the training distribution and provide ground-truth wavefields for quantitative evaluation. They also contain data larger and more complex than the $256\times256$ training samples. The field datasets are entirely unseen during training and introduce an additional synthetic-to-real domain gap. For each task, SeisFlow is compared with an established conventional processing method. The evaluation datasets, dimensions, strategies, and baselines are summarized in Table~\ref{tab:evaluation_datasets}. In total, four unseen synthetic datasets and four field datasets are used for evaluation.
\begin{table*}[t]
\centering
\caption{Summary of the evaluation datasets and benchmark settings for the five seismic processing tasks. The evaluation includes unseen synthetic data for out-of-distribution quantitative assessment and field data for testing generalization to real seismic observations. A conventional seismic processing method is used as a baseline for each task.}
\label{tab:evaluation_datasets}

\resizebox{\textwidth}{!}{%
\begin{tabular}{|l|c|c|c|c|c|c|}
\hline
\textbf{Task}
& \textbf{Synthetic}
& Size ($N_x \times N_t$)& \textbf{Field}
& \textbf{Size} ($N_x \times N_t$)
& \textbf{Evaluation (Synthetic / Field)}

& \textbf{Conventional baseline}
\\
\hline

Seismic interpolation
& Arid Acoustic
& $256\times512$
& CGG 
& $336\times336$
& Quantitative / Quantitative
& DCT--POCS
\\

Low-frequency extrapolation
& Overthrust
& $512\times512$
& CGG
& $336\times336$
& Quantitative / Qualitative
& IGR
\\

Seismic denoising
& BP 2004
& $800\times 800$
& Noisy CGG, Volve
& $336\times336$, $480\times512$
& Quantitative / Qualitative
& Wavelet Shrinkage
\\

Ground-roll attenuation
& Arid elastic
& $384\times512$
& Oz 25
& $336\times336$
& Quantitative / Qualitative
& $f$--$k$ filtering
\\

Diffraction separation
& Pluto
& $1280\times128$
& Viking
& $256\times 768$
& Qualitative
& Plane-wave destruction (PWD)
\\

\hline
\end{tabular}%
}
\end{table*}

\section{Results}
\begin{table*}[t]
    \centering

    \caption{Quantitative comparison of SeisFlow with conventional methods across synthetic seismic processing tasks and test conditions. The conventional method used for each task is specified in the corresponding task description. Higher values indicate better performance for all metrics, with the best value for each test condition highlighted in bold.}

    \label{tab:quantitative_benchmark}

    \renewcommand{\arraystretch}{1.2}
    \setlength{\tabcolsep}{4pt}

    \resizebox{\textwidth}{!}{%
    \begin{tabular}{|l|l|c|c|c|c|c|c|}
        \hline

        \multirow{2}{*}{\textbf{Task}}
        & \multirow{2}{*}{\textbf{Example}}
        & \multicolumn{3}{|c|}{\textbf{SeisFlow}}
        & \multicolumn{3}{|c|}{\textbf{Conventional Method}}
        \\

        \cline{3-5}
        \cline{6-8}

        &
        & \textbf{SNR (dB)}
        & \textbf{SSIM}
        & \textbf{Local Corr.}
        & \textbf{SNR (dB)}
        & \textbf{SSIM}
        & \textbf{Local Corr.}
        \\

        \hline

        \multirow{4}{*}{Seismic interpolation and reconstruction}
        & Regular interpolation (95\% missing)
        & \textbf{11.597}
        & \textbf{0.8822}
        & \textbf{0.8539}
        & 2.795
        & 0.6827
        & 0.6015
        \\

        & Irregular interpolation (95\% missing)
        & \textbf{3.840}
        & \textbf{0.7975}
        & \textbf{0.7888}
        & 0.675
        & 0.5991
        & 0.5032
        \\

        & Regular reconstruction (50\% missing)
        & \textbf{12.339}
        & \textbf{0.9826}
        & \textbf{0.9546}
        & 8.103
        & 0.9021
        & 0.8447
        \\

        & Irregular reconstruction (53\% missing)
        & 2.558
        & \textbf{0.8340}
        & \textbf{0.7598}
        & \textbf{3.987}
        & 0.7685
        & 0.6688
        \\

        \hline

        \multirow{3}{*}{Seismic denoising}
        & Random noise (10 dB)
        & \textbf{11.339}
        & \textbf{0.8983}
        & 0.8085
        & 9.237
        & 0.8443
        & \textbf{0.8608}
        \\

        & Random noise (0.1 dB)
        & \textbf{9.989}
        & \textbf{0.8285}
        & \textbf{0.7512}
        & 5.751
        & 0.4419
        & 0.6882
        \\

        & Bad traces
        & \textbf{9.659}
        & 0.7856
        & 0.7330
        & 5.495
        & \textbf{0.7927}
        & \textbf{0.8096}
        \\

        \hline

        \multirow{4}{*}{Ground-roll attenuation}
        
        & \multicolumn{7}{|l|}{\textit{Separated clean data}} \\
        & Weak ground roll (10\%)
        & \textbf{5.277}
        & 0.7863
        & 0.4650
        & 3.423
        & \textbf{0.8266}
        & \textbf{0.7184}
        \\

        & Strong ground roll (50\%)
        & \textbf{0.945}
        & \textbf{0.5521}
        & \textbf{0.1887}
        & -20.947
        & 0.3112
        & 0.0700
        \\

        \cline{2-8}
        & \multicolumn{7}{|l|}{\textit{Separated ground roll}} \\
        & Weak ground roll (10\%)
        & \textbf{9.798}
        & 0.8345
        & \textbf{0.5147}
        & 7.944
        & \textbf{0.8369}
        & 0.3174
        \\

        & Strong ground roll (50\%)
        & \textbf{19.446}
        & \textbf{0.9580}
        & \textbf{0.6827}
        & -2.447
        & 0.5322
        & -0.3242
        \\

        \hline

        \multirow{2}{*}{Low-frequency extrapolation}
        & Recovery below 5 Hz
        & \textbf{9.559}
        & \textbf{0.8451}
        & \textbf{0.4496}
        & 0.768
        & 0.7569
        & 0.4450
        \\

        & Recovery below 2.5 Hz
        & \textbf{10.128}
        & \textbf{0.9251}
        & \textbf{0.7409}
        & 0.089
        & 0.7701
        & -0.0129
        \\

        \hline
    \end{tabular}
    }

\end{table*}
\begin{table*}[t]
    \centering

\caption{Quantitative comparison of SeisFlow with conventional methods across field seismic processing tasks and test conditions. The complete field data are used as reference data where available, and the corresponding incomplete or contaminated observations are generated under controlled test conditions. Higher values indicate better performance for all metrics, with the best value for each test condition highlighted in bold.} 

    \label{tab:field_quantitative_benchmark}

    \renewcommand{\arraystretch}{1.2}
    \setlength{\tabcolsep}{5pt}

    \resizebox{\textwidth}{!}{%
    \begin{tabular}{|l|l|c|c|c|c|c|c|}
        \hline

        \multirow{2}{*}{\textbf{Task}}
        & \multirow{2}{*}{\textbf{Example}}
        & \multicolumn{3}{|c|}{\textbf{SeisFlow}}
        & \multicolumn{3}{|c|}{\textbf{DCT-POCS}}
        \\

        \cline{3-5}
        \cline{6-8}

        &
        & \textbf{SNR (dB)}
        & \textbf{SSIM}
        & \textbf{Local Corr.}
        & \textbf{SNR (dB)}
        & \textbf{SSIM}
        & \textbf{Local Corr.}
        \\

        \hline


        \multirow{4}{*}{Seismic interpolation and reconstruction}

        & Regular interpolation (80\% missing)
        & \textbf{17.447}
        & \textbf{0.9893}
        & \textbf{0.5892}
        & 2.407
        & 0.9185
        & 0.3509
        \\

        & Regular interpolation (90\% missing)
        & \textbf{4.668}
        & \textbf{0.9651}
        & \textbf{0.5279}
        & -1.680
        & 0.7913
        & 0.0019
        \\

        & Regular reconstruction (50\% missing)
        & \textbf{7.343}
        & \textbf{0.9765}
        & \textbf{0.5299}
        & 2.728
        & 0.8755
        & 0.3801
        \\

        & Irregular reconstruction (46.4\% missing)
        & \textbf{1.608}
        & \textbf{0.9519}
        & \textbf{0.5048}
        & -3.394
        & 0.6960
        & -0.0224
        \\

        \hline


        \multirow{1}{*}{Seismic denoising}

        & Random noise (0.1 dB)
        & \textbf{13.507}
        & \textbf{0.9691}
        & \textbf{0.3369}
        & 6.277
        & 0.7726
        & 0.3032
        \\

        \hline

    \end{tabular}
    }

\end{table*}
This section evaluates the effectiveness and generalization capability of SeisFlow across five seismic processing tasks, including seismic interpolation and reconstruction, low-frequency extrapolation, seismic denoising, ground-roll attenuation, and diffraction separation. We first evaluate SeisFlow on unseen synthetic data, where quantitative comparisons with conventional processing methods can be performed using the available reference wavefields. We then examine its performance on field data to assess the generalization of the learned prior and the guidance mechanism to real seismic observations. For each task, both qualitative comparisons and, where reference data are available, quantitative metrics are reported. A summary of the quantitative evaluation metrics across all experiments is provided in Table~\ref{tab:quantitative_benchmark} and \ref{tab:field_quantitative_benchmark}.

\subsection{Synthetic Data Examples}

\subsubsection{Seismic Interpolation and Reconstruction}

\begin{figure*}[p!]
    \centering
    \includegraphics[width=1\textwidth]{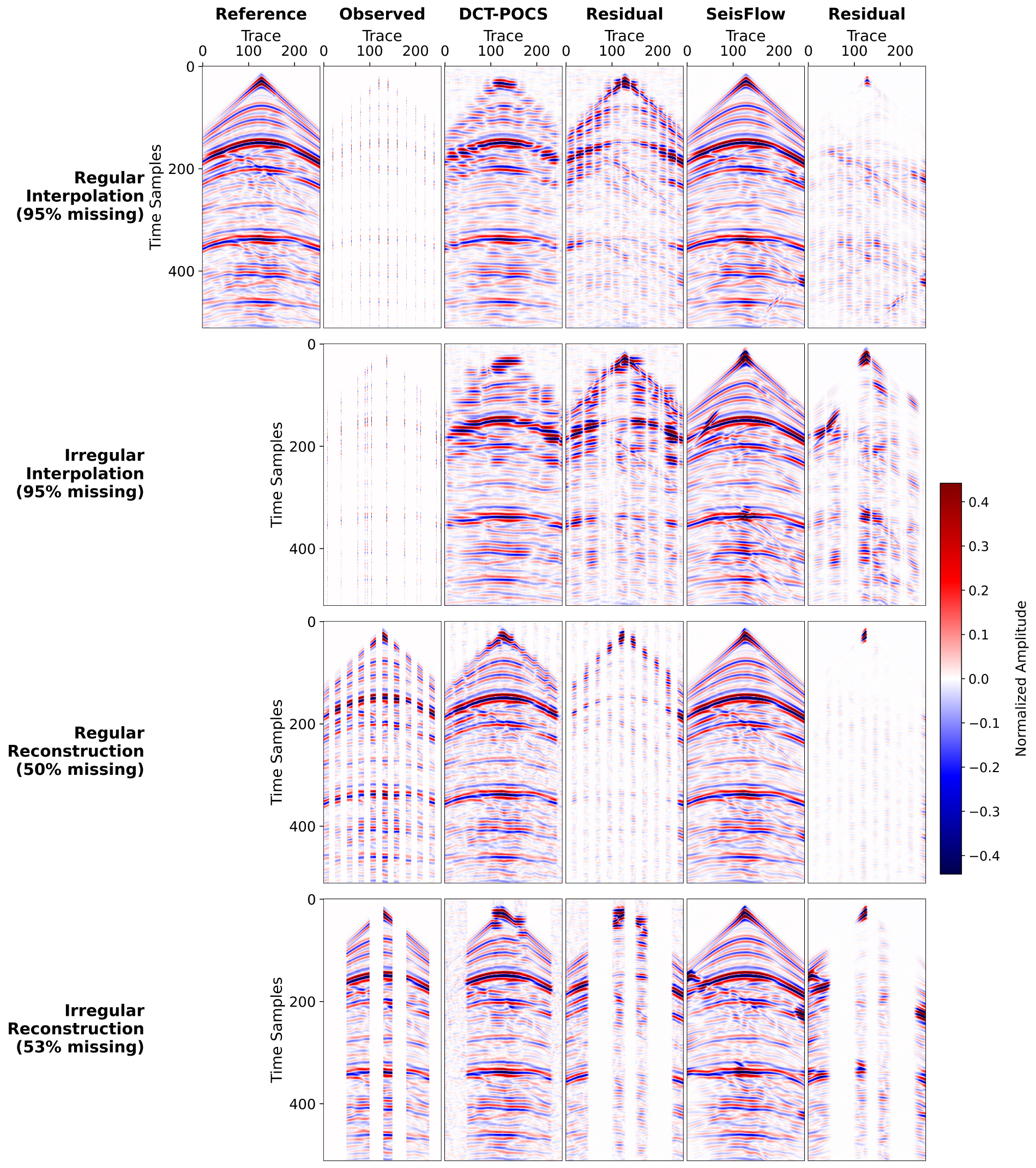}
    \caption{Synthetic results of seismic interpolation and reconstruction under highly incomplete sampling. From left to right: reference (ground truth), observed data, DCT--POCS result, DCT--POCS residual, SeisFlow result, and SeisFlow residual. The four rows correspond to regular interpolation with 95\% missing traces, irregular interpolation with 95\% missing traces, regular reconstruction with 50\% missing data, and irregular reconstruction with 53\% missing data, respectively. The reference wavefield is shown only in the first row as the ground truth and is shared by all cases. All panels use the same normalized-amplitude scale.}
    \label{fig:synthetic_interpolation}
\end{figure*}

We first evaluate SeisFlow on seismic interpolation and reconstruction using synthetic shot gathers with available reference wavefields from the Arid acoustic dataset. As shown in Figure~\ref{fig:synthetic_interpolation}, four cases are considered, including regular and irregular interpolation and reconstruction. The interpolation experiments represent particularly severe undersampling conditions, with up to 95\% of the seismic traces missing. Under such extreme sampling sparsity, only a small fraction of the original wavefield is directly observed, making recovery of the continuous seismic events highly challenging. The reconstruction cases are similarly demanding, as large portions of the wavefield are removed, leaving limited or no direct observations within the missing regions.

For comparison, we use the discrete cosine transform--based projection onto convex sets (DCT--POCS)\cite{paek1998pocs} method as a conventional reconstruction baseline. DCT--POCS iteratively exploits the sparsity of seismic data in the transform domain together with the observed samples to reconstruct the missing wavefields. It therefore provides a representative conventional approach for comparison with the proposed prior-guided reconstruction. As shown in Figure~\ref{fig:synthetic_interpolation}, DCT--POCS can recover the general seismic events but exhibits noticeable discontinuities and reconstruction artifacts, particularly in regions with a large amount of missing data. In contrast, SeisFlow produces more continuous seismic events and recovers the missing regions with structures that are more consistent with the observed traces. This improvement is particularly evident under the extreme undersampling conditions, where only 5\% of the traces are directly observed. The quantitative comparisons of the four cases are summarized in Table~\ref{tab:quantitative_benchmark}. Notably, even in the irregular reconstruction case, where a large missing region is located near the edge of the gather and the available observations provide limited direct constraints, SeisFlow successfully recovers the hyperbolic events and maintains a physically plausible wavefield structure.

\begin{figure*}[htbp!]
    \centering
    \includegraphics[width=0.8\textwidth]{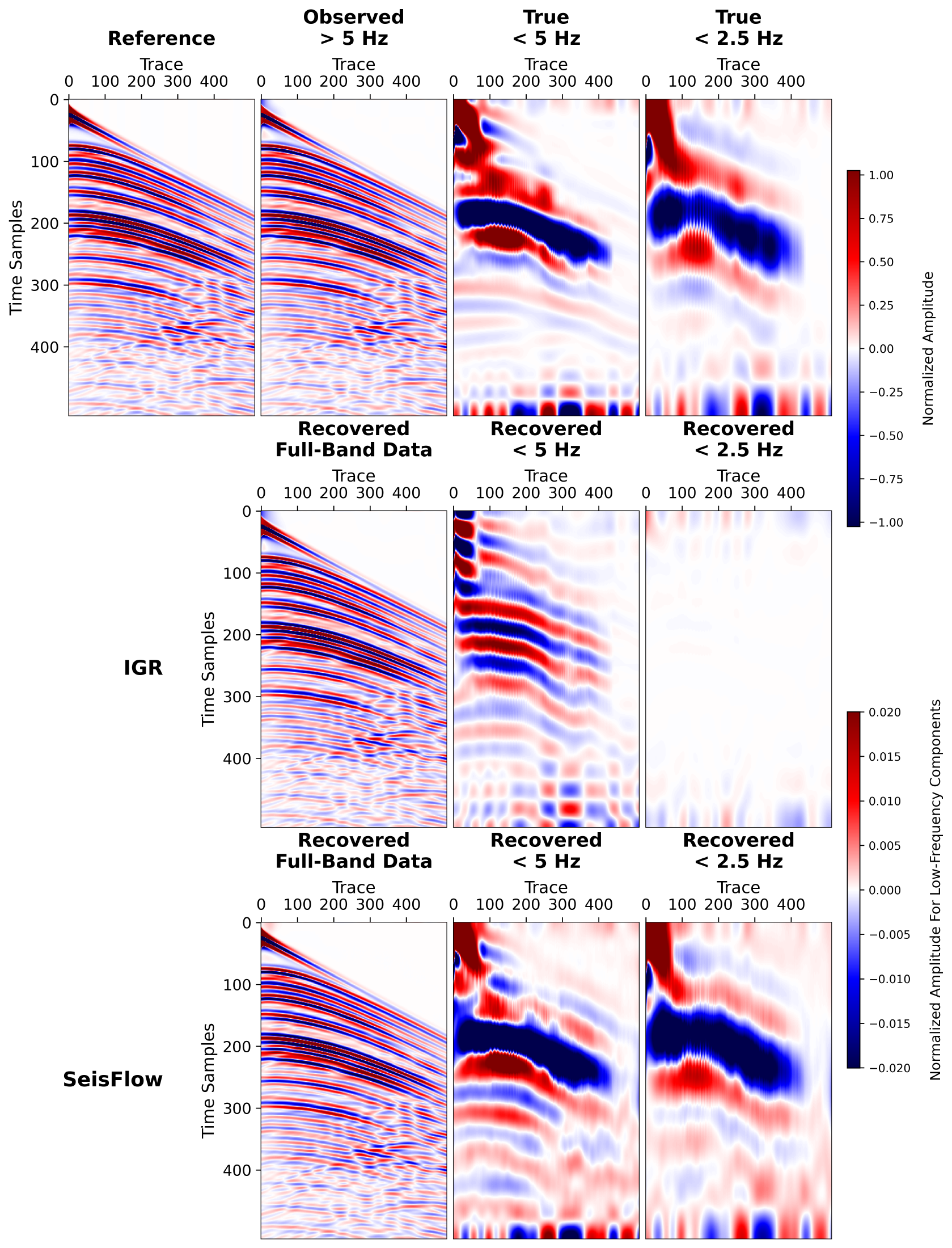}
    \caption{Synthetic results of low-frequency extrapolation. The reference wavefield represents the ground truth. The observed data are generated by applying a 5-Hz high-pass filter to the reference wavefield and are used as the guidance data for full-band reconstruction. The true $<5$-Hz components are obtained from the reference wavefield, while the $<2.5$-Hz components are obtained by applying a 2.5-Hz low-pass filter to the reference and recovered full-band wavefields. The rows show the results obtained using IGR and SeisFlow, respectively.}
    \label{fig:synthetic_low_frequency}
\end{figure*}

\begin{figure*}[htbp!]
    \centering
    \includegraphics[width=0.5\textwidth]{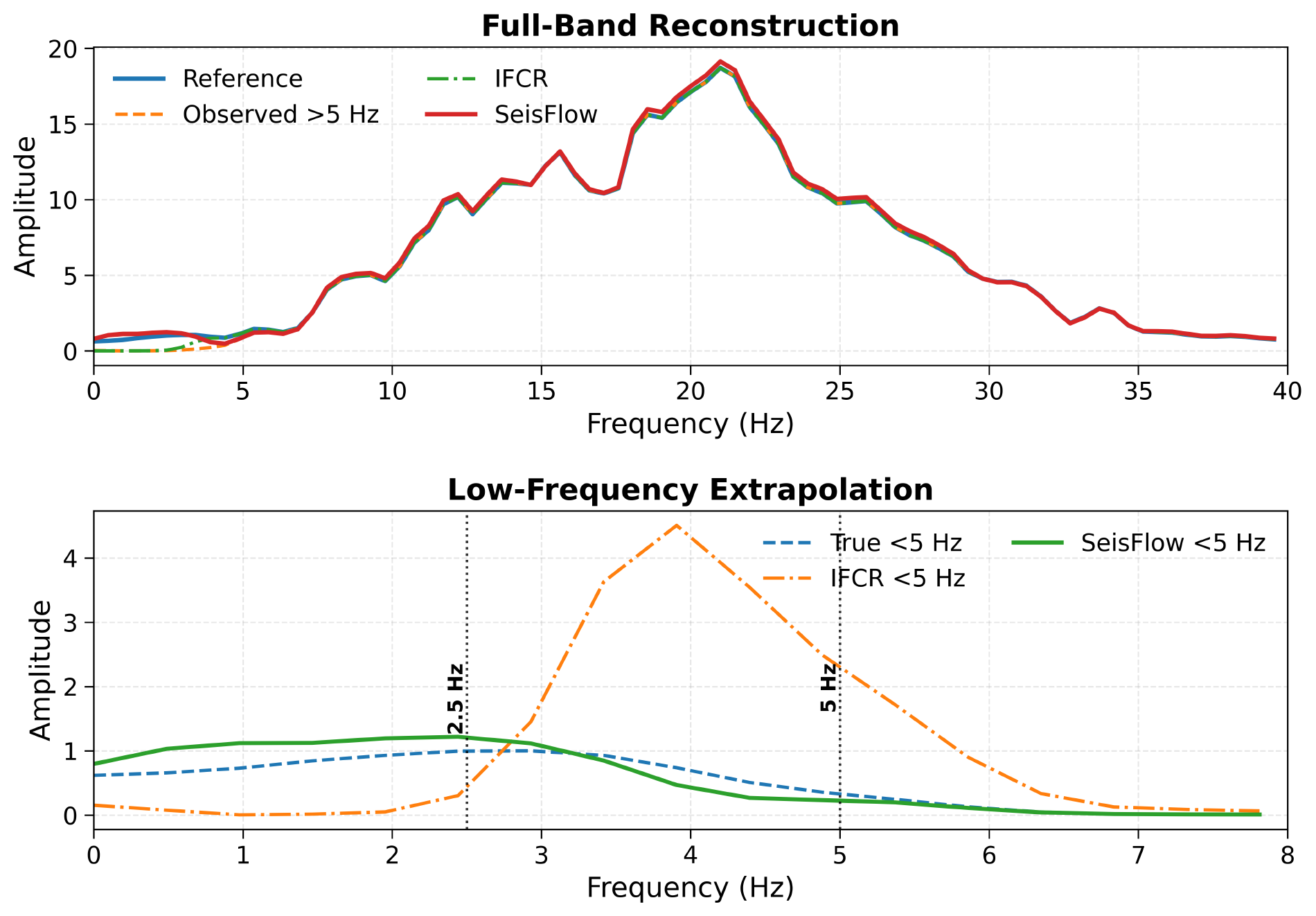}
    \caption{Frequency-domain analysis of the synthetic low-frequency extrapolation experiment. The upper panel compares the amplitude spectra of the reference, observed ($>5$ Hz), and full-band wavefields recovered by the iterative gradient-based method and SeisFlow. The observed data are generated by applying a 5-Hz high-pass filter to the reference wavefield and are used as the guidance data for full-band reconstruction. The lower panel compares the true and recovered low-frequency spectra below 5 Hz. The true $<5$-Hz spectrum is obtained from the reference wavefield, while the corresponding recovered spectra are obtained by applying a 5-Hz low-pass filter to the reconstructed full-band wavefields. The $<2.5$-Hz range is highlighted to further examine the recovery of the most severely missing low-frequency components.}
    \label{fig:synthetic_low_frequency_spectra}
\end{figure*}
\subsubsection{Low-Frequency Extrapolation}
\label{sec: lowf_syn}
We next evaluate SeisFlow for low-frequency extrapolation using the Overthrust dataset, for which the complete wavefield is available as the ground truth. As shown in Figure~\ref{fig:synthetic_low_frequency}, a 5-Hz high-pass filter is applied to the ground-truth wavefield to remove the frequency components below 5 Hz. The resulting above-5-Hz data are used as the observed guidance data for reconstructing the full-band wavefield, while the removed $<5$-Hz components provide the reference for evaluating the extrapolation results.

For comparison, we use an iterative gradient-based reconstruction (IGR) method as shown in Eq.~\eqref{eq:direct_inverse}. Starting from an all-zero initial full-band estimate, the method applies the same high-pass operator used to generate the observed data and iteratively updates the full-band estimate by minimizing the observation-consistency loss. As shown in Figure~\ref{fig:synthetic_low_frequency}, the method introduces low-frequency energy into the reconstructed wavefield, but the recovered structures differ substantially from the true $<5$-Hz components. In contrast, SeisFlow recovers $<5$-Hz components that more closely match the reference low-frequency wavefield, with both the event geometry and overall wavefield structures better preserved.

To further examine the recovery of the most severely missing frequency components, we apply a 2.5-Hz low-pass filter to both the reference wavefield and the recovered full-band wavefield. As shown in Figure~\ref{fig:synthetic_low_frequency}, the iterative gradient-based method recovers little meaningful energy below 2.5 Hz, and its recovered $<2.5$-Hz components show a substantial discrepancy from the true low-frequency wavefield. In contrast, SeisFlow recovers obvious low-frequency structures that closely match the true $<2.5$-Hz components, including their overall event geometry and amplitude distribution.

We further examine the recovered low-frequency content in the frequency domain. Figure~\ref{fig:synthetic_low_frequency_spectra} compares the frequency spectra of the reference, observed, and recovered full-band data, together with the extrapolated low-frequency components. The observed data contain no energy below 5 Hz by construction. Although the iterative gradient-based method introduces low-frequency energy into the reconstructed wavefield, its spectral distribution differs substantially from the true low-frequency spectrum, particularly within the missing $<5$-Hz band. In contrast, the spectrum of the SeisFlow reconstruction more closely follows the reference spectrum, indicating that SeisFlow recovers not only visually plausible low-frequency structures but also more consistent low-frequency spectral content. The quantitative comparisons in Table~\ref{tab:quantitative_benchmark} further support these observations.

\subsubsection{Seismic Denoising}

\begin{figure*}[htbp!]
    \centering
    \includegraphics[width=1\textwidth]{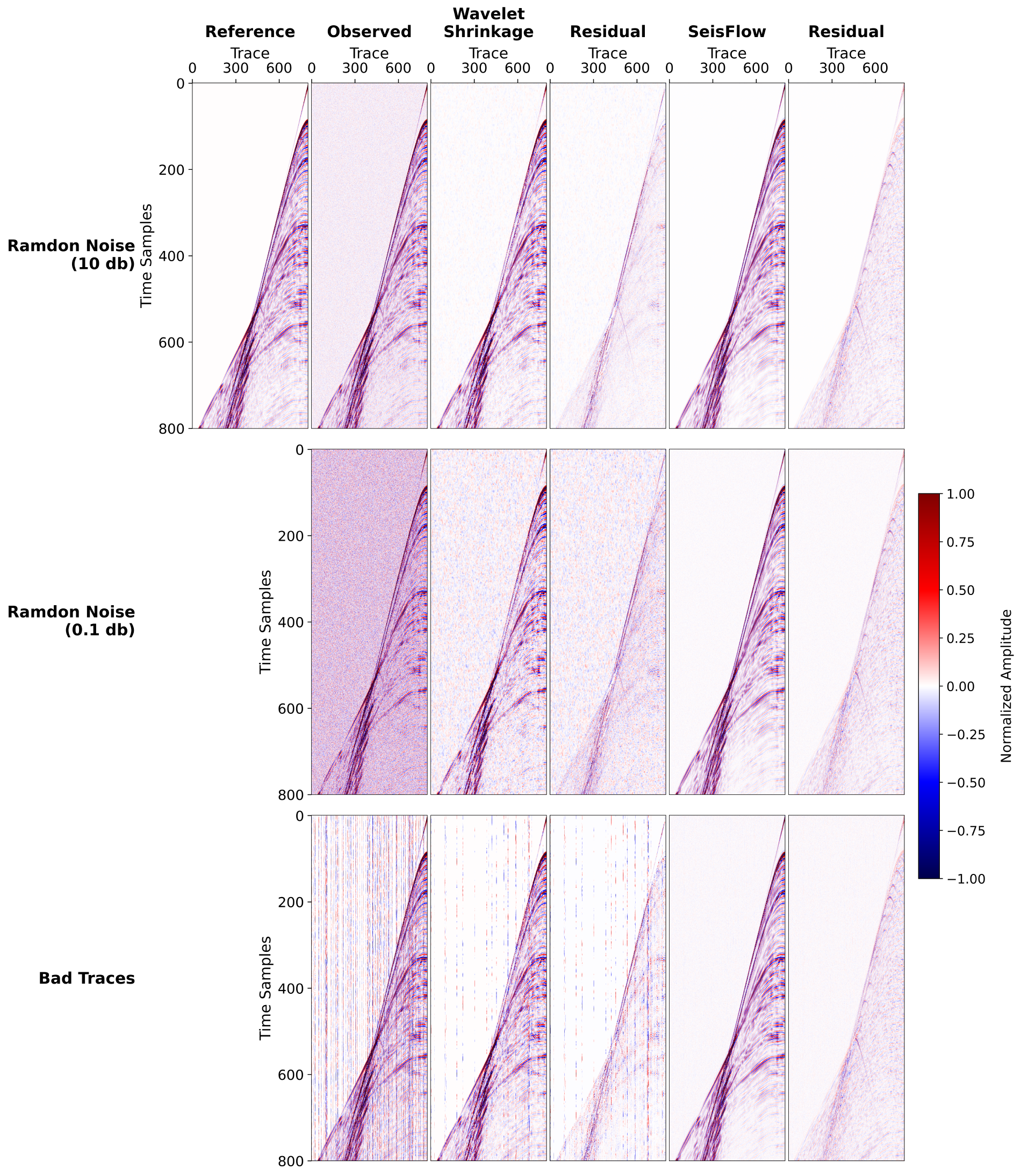}
    \caption{Synthetic results of seismic denoising on the BP 2004 dataset. From left to right: reference, noisy observed data, Wavelet Shrinkage result, Wavelet Shrinkage residual, SeisFlow result, and SeisFlow residual. The three rows correspond to observed data contaminated with random noise at 10-dB SNR, random noise at 0.1-dB SNR, and bad-trace contamination, respectively. All panels use the same normalized-amplitude scale.}
    \label{fig:synthetic_denoising}
\end{figure*}

We next evaluate SeisFlow for seismic denoising using synthetic BP 2004 data. Three contamination scenarios are considered, including random noise at 10-dB SNR, random noise at 0.1-dB SNR, and bad-trace contamination, as shown in Figure~\ref{fig:synthetic_denoising}. These cases evaluate SeisFlow under different noise levels and fundamentally different types of seismic data degradation.

For comparison, we use wavelet shrinkage \cite{donoho1995noising} as a conventional denoising baseline. As shown in Figure~\ref{fig:synthetic_denoising}, wavelet shrinkage can suppress a substantial portion of the random noise in the 10-dB case. However, the 0.1-dB case represents an extremely severe noise condition, where the noise energy is substantially stronger than the underlying seismic signal. Under this condition, wavelet shrinkage exhibits noticeable residual noise and loss of coherent seismic events.

In contrast, SeisFlow recovers the major coherent seismic events while substantially suppressing the contamination, even under the extremely noisy 0.1-dB condition. SeisFlow also performs effectively in the bad-trace case, where the degradation is not additive random noise but localized corruption of individual traces. The results show that SeisFlow remains effective under both severe random noise and localized trace corruption. The quantitative comparisons of the three cases are summarized in Table~\ref{tab:quantitative_benchmark}.

\subsubsection{Ground-Roll Attenuation}

\begingroup\emergencystretch=1em
We next evaluate SeisFlow for ground-roll attenuation using Arid synthetic elastic seismic data. Unlike random noise, ground roll is a strong and coherent wavefield component that can overlap spatially and temporally with reflection events, making its attenuation particularly challenging. To obtain the clean reflection wavefield and ground-roll components separately, we follow the simulation strategy and Arid elastic models described by Li et al. \cite{li2024conditional}. The two components are then combined to generate the contaminated observed data, which are used as the guidance data for SeisFlow. Two ground-roll contamination cases are considered, corresponding to weak and strong ground-roll contamination, with the ground-roll energy accounting for 10\% and 50\% of the original ground-roll energy, respectively.
\par\endgroup

\begin{figure*}[htbp!]
    \centering
    \includegraphics[width=1\textwidth]{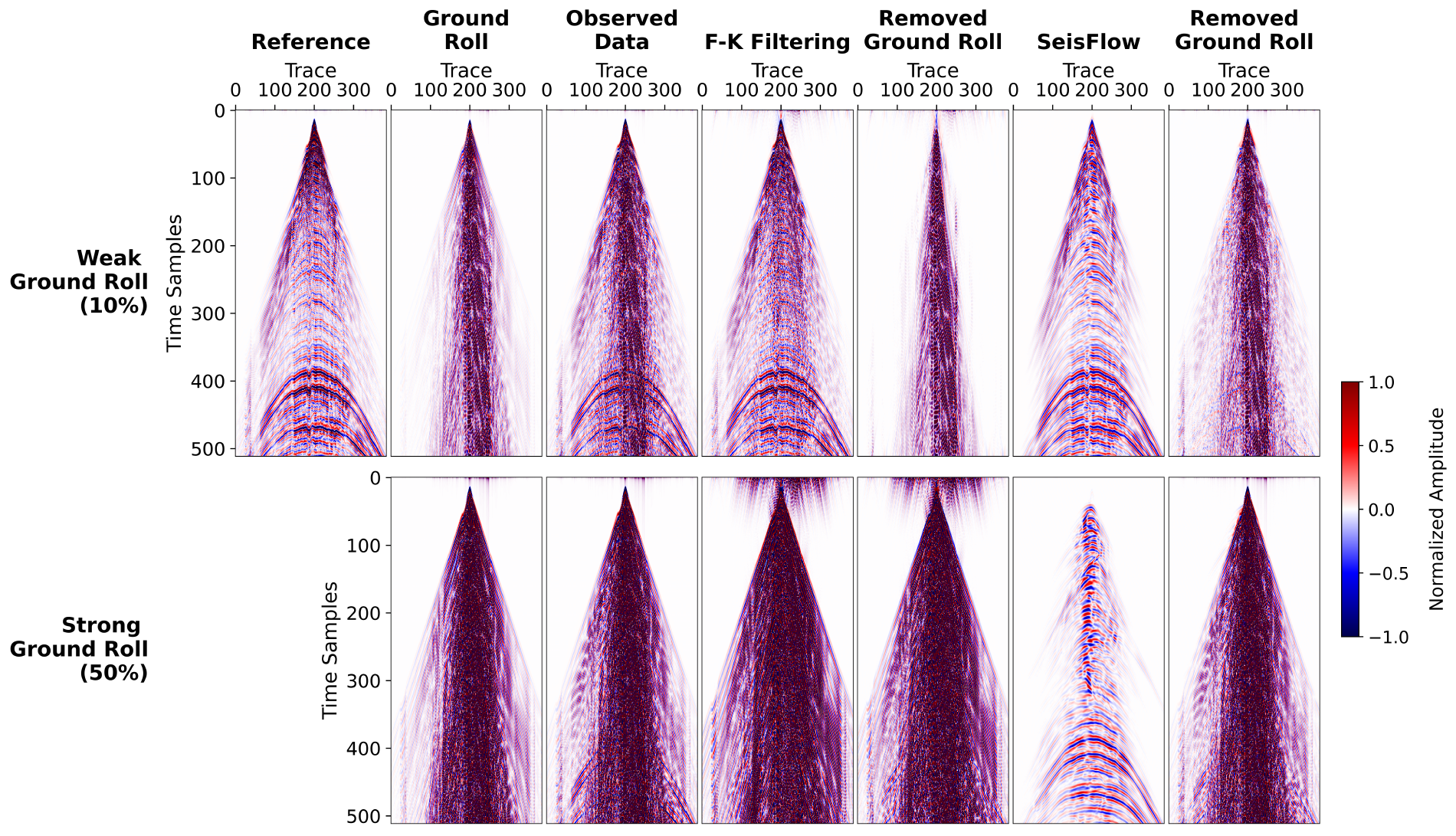}
    \caption{Synthetic results of ground-roll attenuation on the Arid elastic dataset. The two rows correspond to weak and strong ground-roll contamination, with ground-roll energy accounting for 10\% and 50\% of the data, respectively. From left to right: reference, ground roll, contaminated observed data, $f$-$k$ filtering result, ground roll removed by $f$-$k$ filtering, SeisFlow result, and ground roll removed by SeisFlow. All panels use the same normalized-amplitude scale.}
    \label{fig:synthetic_ground_roll}
\end{figure*}

For comparison, we use conventional $f$--$k$ filtering \cite{askari2008ground} as the baseline. As shown in Figure~\ref{fig:synthetic_ground_roll}, $f$--$k$ filtering can attenuate the ground-roll energy in the weak contamination case, but its ability to separate ground roll from the desired reflection wavefield becomes limited as the ground-roll energy increases. In the strong ground-roll case, substantial ground-roll energy remains after filtering, while parts of the reflection events are also attenuated or distorted. In contrast, SeisFlow effectively suppresses the ground-roll contamination while preserving the major reflection events in both cases. The improvement is particularly evident in the strong ground-roll case, where the ground-roll energy accounts for 50\% of the original ground-roll energy and substantially obscures the underlying reflection wavefield.

To further evaluate the ground-roll separation, we subtract the recovered clean wavefield from the observed data to obtain the estimated ground-roll component. The separated ground-roll results show that SeisFlow recovers the coherent ground-roll component while preserving its major wavefield characteristics. Together with the recovery of the clean reflection wavefield, these results show that SeisFlow can recover the desired reflection wavefield and estimate the coherent ground-roll component even under strong contamination. The quantitative comparisons of the two cases are summarized in Table~\ref{tab:quantitative_benchmark}.

\subsubsection{Diffraction Separation}

\begingroup\emergencystretch=1em
We finally evaluate SeisFlow for diffraction separation using the synthetic Pluto model. Unlike the previous denoising experiments, diffraction separation aims to separate two coherent seismic wavefield components, namely reflections and diffractions. The observed data contain both components, and the objective is to recover the reflection wavefield and subsequently obtain the diffraction component from their difference.
\par\endgroup

\begin{figure*}[htbp!]
    \centering
    \includegraphics[width=1\textwidth]{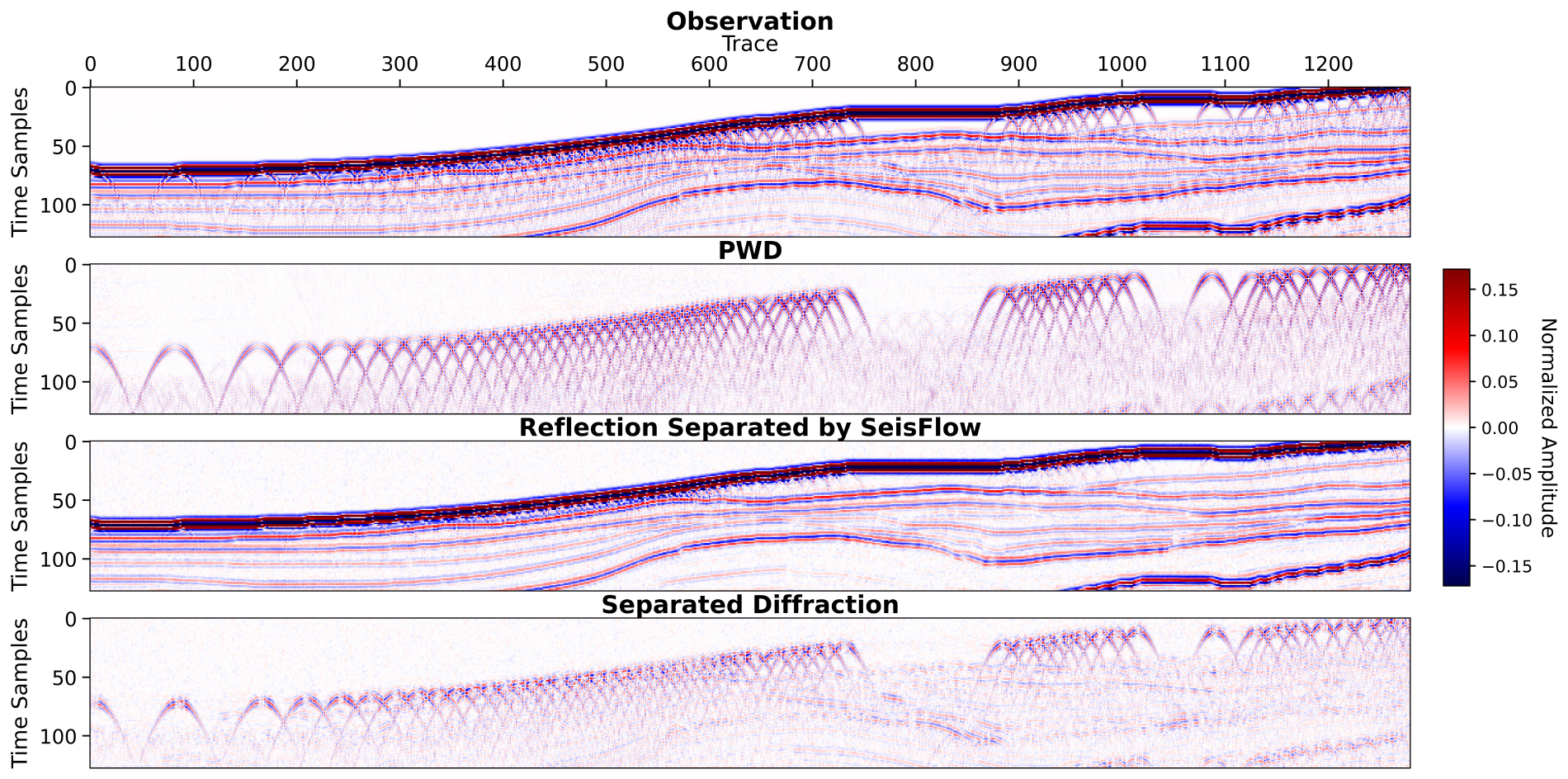}
    \caption{Synthetic results of diffraction separation on the Pluto model. From top to bottom: observed full wavefield, reflection estimated using plane-wave destruction (PWD), reflection separated by SeisFlow, and the corresponding separated diffraction wavefield. The diffraction component is obtained by subtracting the estimated reflection wavefield from the observed data.}
    \label{fig:synthetic_diffraction}
\end{figure*}

For comparison, we use plane-wave destruction (PWD) \cite{fomel2002applications} as the conventional baseline. As shown in Figure~\ref{fig:synthetic_diffraction}, PWD is able to identify and separate energy associated with the high-slope diffraction events. However, the separated diffraction contains noticeable noise, and the apexes of several diffraction events are partially missing, indicating incomplete recovery of the diffraction wavefield. In contrast, SeisFlow produces a cleaner separated diffraction wavefield while preserving the apexes and overall geometry of the diffraction events more effectively. The recovered diffraction events are also more coherent and continuous than those obtained using PWD. These results show that SeisFlow can also be applied to the separation of different coherent seismic wavefield components, extending the framework beyond reconstruction and noise attenuation.
    
\subsection{Field Data Examples}

To further evaluate the transferability of the pretrained SeisFlow model, we apply the same model directly to field seismic data that are entirely unseen during training. No task-specific or dataset-specific retraining is performed, providing a stringent test of whether the synthetic-trained seismic prior can generalize to real seismic observations.

\subsubsection{Seismic Interpolation and Reconstruction}

\begin{figure*}[htbp!]
    \centering
    \includegraphics[width=1\textwidth]{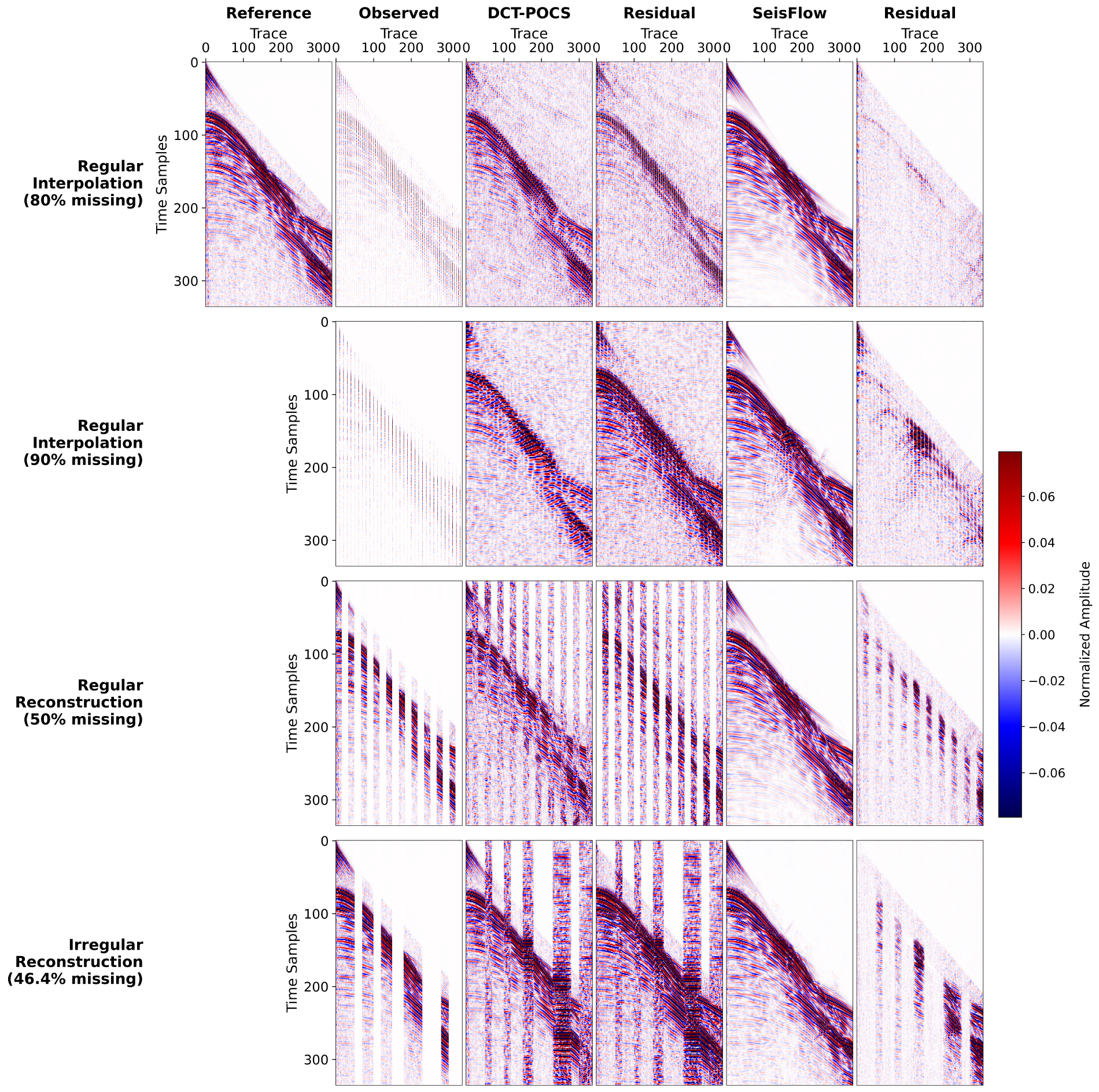}
    \caption{Field-data results of seismic interpolation and reconstruction on the CGG dataset. From left to right: reference, observed data, DCT--POCS result, DCT--POCS residual, SeisFlow result, and SeisFlow residual. The four rows correspond to regular interpolation with 80\% missing traces, regular interpolation with 90\% missing traces, regular reconstruction with 50\% missing data, and irregular reconstruction with 46.4\% missing data, respectively. All panels use the same normalized-amplitude scale.}
    \label{fig:field_cgg_interpolation_reconstruction}
\end{figure*}

We first evaluate the transferability of the pretrained SeisFlow model to field seismic data using the CGG dataset. The results are shown in Figure~\ref{fig:field_cgg_interpolation_reconstruction}. Four challenging cases are considered, including regular and irregular interpolation and reconstruction. The interpolation cases contain 80\% and 90\% missing traces, while 50\% and 46.4\% of the data are missing in the regular and irregular reconstruction cases, respectively. These highly incomplete observations provide a stringent test of the transferability of SeisFlow to field data.

As shown in Figure~\ref{fig:field_cgg_interpolation_reconstruction}, DCT--POCS can recover the general seismic events from the incomplete observations, but noticeable artifacts and discontinuities remain, particularly under the more severe missing-data conditions. In contrast, SeisFlow produces more continuous and coherent seismic events across the missing regions. This improvement is particularly evident in the 90\%-missing case, where only a small fraction of the field observations is available. Despite the extremely sparse observations, SeisFlow recovers the major wavefield structures and maintains their spatial continuity. The irregular reconstruction case further shows that SeisFlow can recover plausible seismic events when large contiguous missing regions provide little direct observational constraint. Importantly, these results are obtained without retraining the FM model on the CGG field data. Quantitative comparisons with DCT--POCS are summarized in Table~\ref{tab:field_quantitative_benchmark}.

\begin{figure*}[htbp!]
    \centering
    \includegraphics[width=\textwidth,height=0.81\textheight,keepaspectratio]{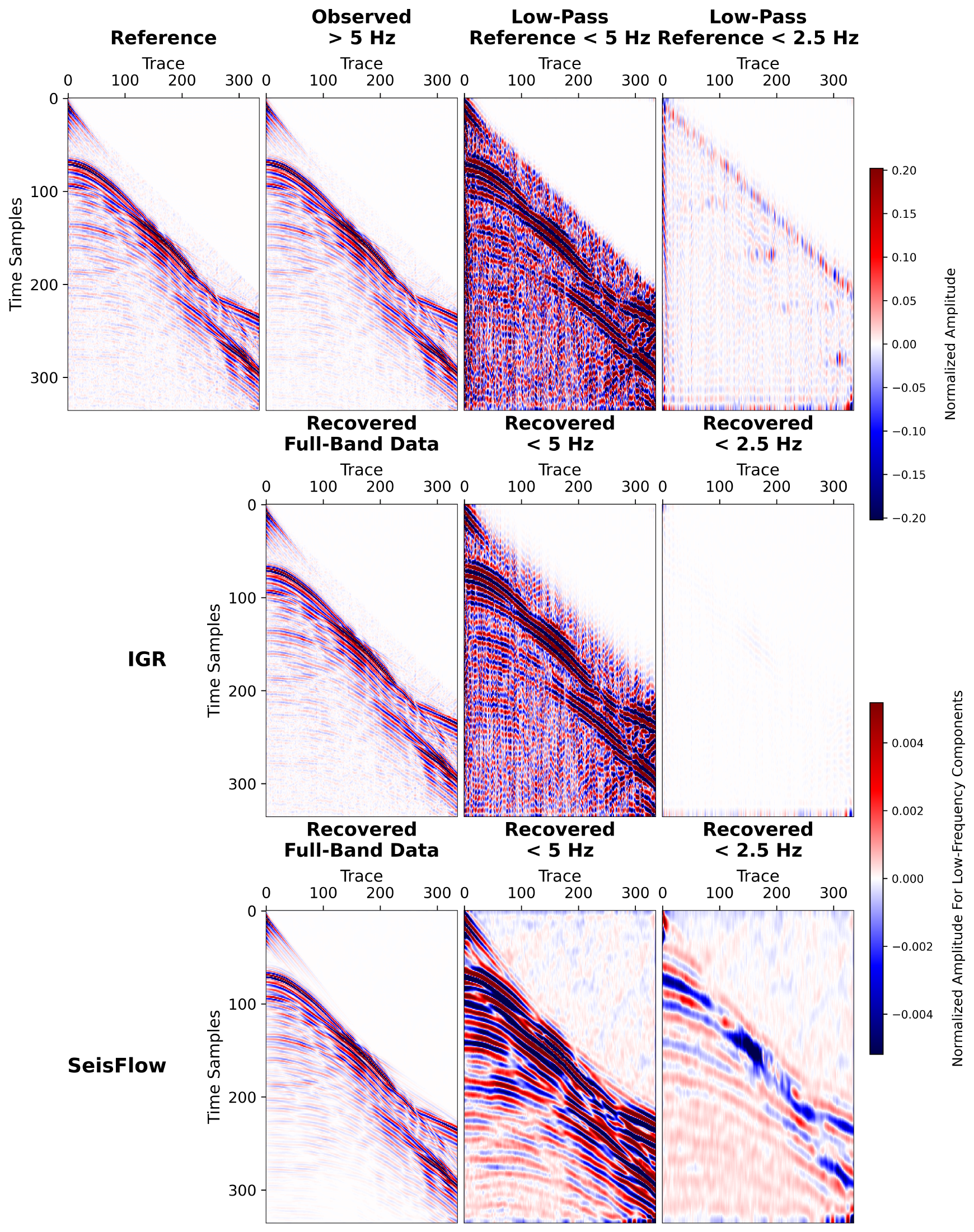}
    \caption{Field-data results of low-frequency extrapolation on the CGG dataset. The top row shows the reference field data, the observed data after removing frequencies below 5~Hz, and the corresponding low-frequency components of the reference data. The second and third rows show the recovered full-band data and the recovered $<5$-Hz and $<2.5$-Hz components obtained using IGR and SeisFlow, respectively. The low-frequency components are extracted from the corresponding full-band results using low-pass filtering. All panels use the same normalized-amplitude scale within each colorbar.}
    \label{fig:field_low_frequency}
\end{figure*}
\begin{figure*}[htbp!]
    \centering
    \includegraphics[width=0.5\textwidth]{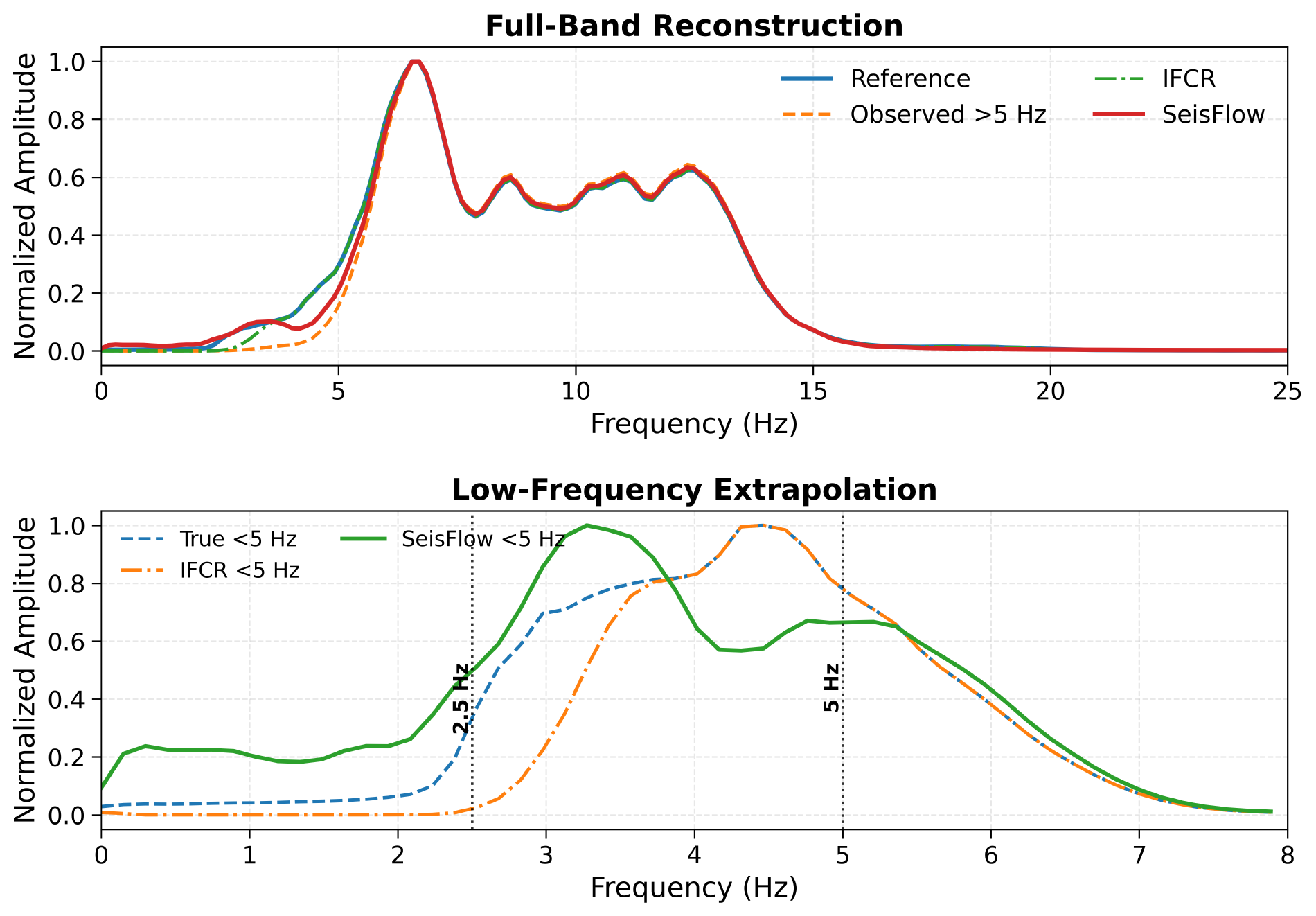}
    \caption{Frequency-domain analysis of low-frequency extrapolation on the CGG field dataset. The top panel compares the normalized amplitude spectra of the reference, observed $>5$-Hz data, IGR reconstruction, and SeisFlow reconstruction over the full frequency range. The bottom panel focuses on the missing $<5$-Hz frequency range and compares the reference low-frequency spectrum with those recovered by IGR and SeisFlow. The vertical dashed lines indicate 2.5~Hz and 5~Hz, respectively.}
    \label{fig:field_low_frequency_spectra}
\end{figure*}
\begin{figure*}[htbp!]
    \centering
    \includegraphics[width=1\textwidth]{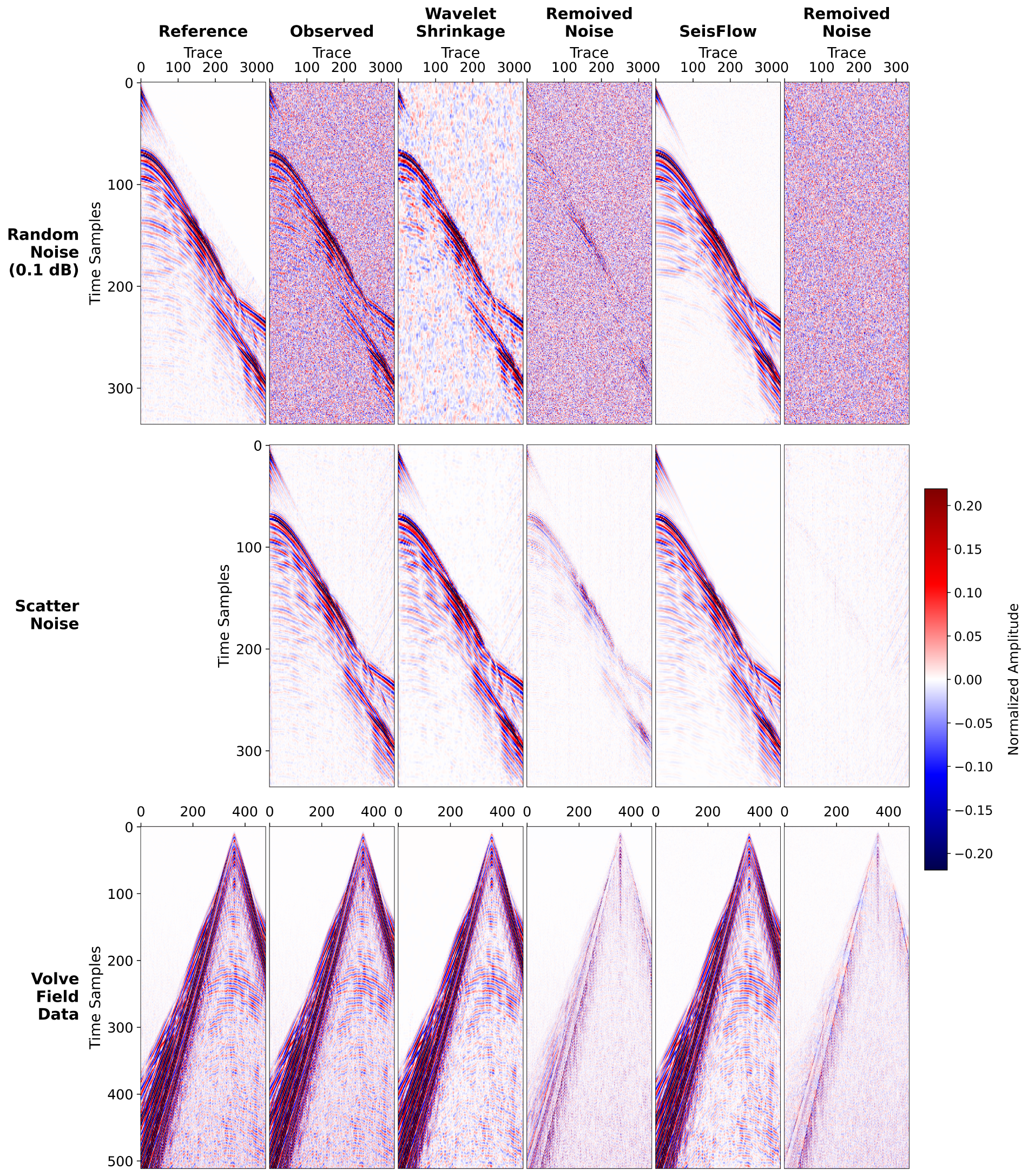}
    \caption{Field-data results of seismic denoising. From left to right: reference, observed data, Wavelet Shrinkage result, removed noise, SeisFlow result, and removed noise. The three rows correspond to CGG data with strong random noise (0.1-dB SNR), CGG data containing back-scattering noise, and Volve field data, respectively. For the random-noise case, the observed data are generated by adding random noise to the reference data. The removed-noise panels are obtained by subtracting the recovered clean data from the observed data. All panels use the same normalized-amplitude scale.}
    \label{fig:field_denoising}
\end{figure*}

\begin{figure*}[htbp!]
    \centering
    \includegraphics[width=1\textwidth]{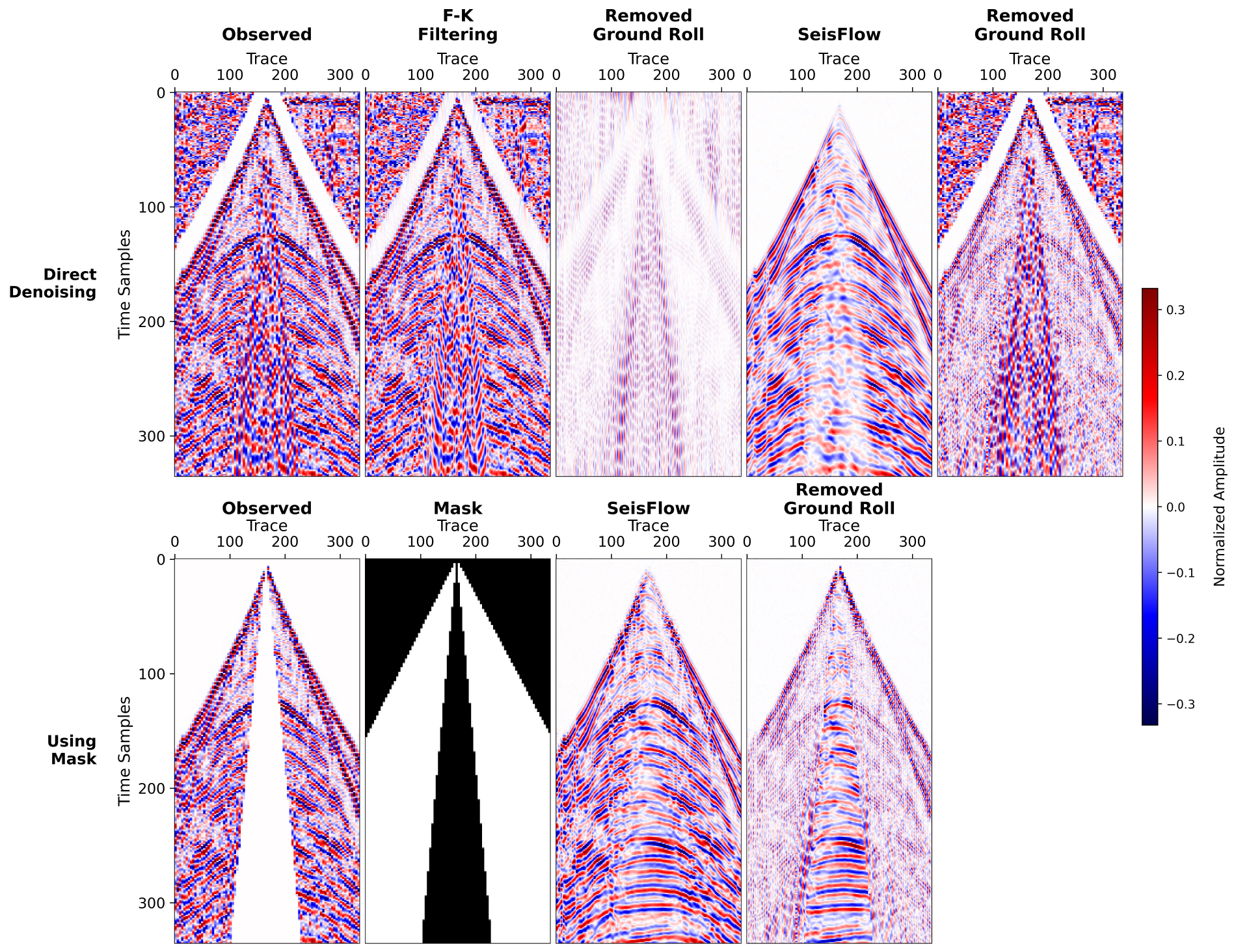}
    \caption{Field-data results of ground-roll attenuation on the Oz\_25 dataset. The first row shows results using an identity mapping operator, with the observed data, $f$--$k$ filtering result, removed ground roll, SeisFlow result, and removed ground roll shown from left to right. The second row demonstrates masked observation guidance. The mask operator is applied to the original observed data, such that only the unmasked regions are used for observation consistency, while the masked regions are generated under the learned seismic prior. From left to right: masked observed data, mask, SeisFlow result, and removed ground roll. All panels use the same normalized-amplitude scale.}
    \label{fig:field_ground_roll}
\end{figure*}

\begin{figure*}[htbp!]
    \centering
    \includegraphics[width=1\textwidth]{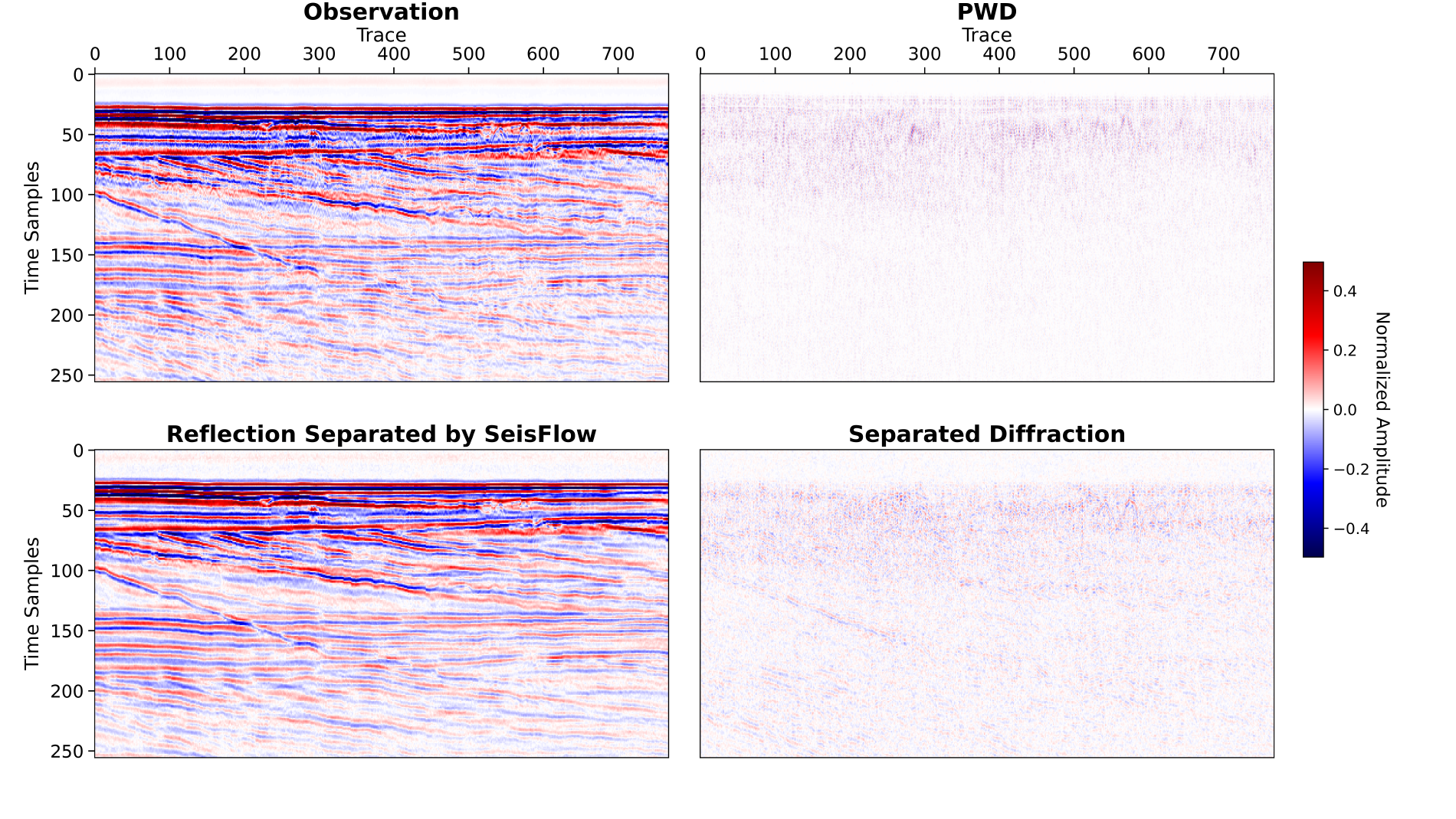}
\caption{Field-data application of seismic diffraction separation on the Viking dataset. The observed data contain both reflection and diffraction components. From left to right and top to bottom: observed data, PWD result, reflection wavefield separated by SeisFlow, and separated diffraction component. The results demonstrate the capability of SeisFlow to separate diffraction energy from field seismic data while preserving the dominant reflection structures. All panels use the same normalized-amplitude scale.}
    \label{fig:field_diffraction}
\end{figure*}
\subsubsection{Low-Frequency Extrapolation}
\label{sec: lowf_field}
We next evaluate SeisFlow for low-frequency extrapolation on the CGG field dataset. As shown in Figure~\ref{fig:field_low_frequency}, the observed data are obtained by applying a 5-Hz high-pass filter to the reference field data, leaving the low-frequency components below 5~Hz largely unobserved. IGR and SeisFlow are then used to reconstruct the full-band wavefield from the same high-frequency observations. To examine the intrinsic low-frequency content of the field data, we further apply a 2.5-Hz low-pass filter to the reference data. Notably, the resulting data contain essentially no discernible seismic energy below 2.5~Hz, indicating that the field observations provide little direct information in this frequency range.

The reconstructed wavefields show a clear difference between the two methods. IGR recovers the dominant high-frequency reflection structures but produces only weak low-frequency components, particularly below approximately 2.5~Hz. In contrast, SeisFlow recovers substantially stronger and more coherent low-frequency structures. This difference is especially evident in the $<2.5$-Hz components, where the IGR result contains little discernible energy, whereas SeisFlow generates coherent large-scale wavefield variations despite the lack of meaningful low-frequency information in the field observations.

Figure~\ref{fig:field_low_frequency_spectra} further compares the frequency spectra of the reconstructed data. Both methods largely preserve the observed high-frequency content, while their low-frequency behavior differs substantially. IGR recovers some energy below 5~Hz but almost no meaningful energy below approximately 2.5~Hz. SeisFlow, in contrast, generates substantial energy in this range. Because the reference field data themselves contain little to no discernible energy below approximately 2.5~Hz, the recovered $<2.5$-Hz components cannot be evaluated against a reliable ground-truth low-frequency wavefield. Therefore, rather than providing a quantitative assessment of low-frequency recovery, this experiment demonstrates the ability of SeisFlow to generate coherent low-frequency structures beyond the frequency content directly available in the field observations.

\subsubsection{Seismic Denoising}

We next evaluate SeisFlow on CGG field data with different types of noise contamination, as shown in Figure~\ref{fig:field_denoising}. The first case considers extremely strong random noise with an SNR of only 0.1~dB. The added noise substantially obscures the reflection events, making recovery of the underlying seismic structures particularly challenging. Wavelet Shrinkage reduces part of the random noise but leaves substantial residual noise. In contrast, SeisFlow more effectively suppresses the strong noise while preserving the major reflection structures and their continuity.

The second case contains coherent back-scattering noise. Unlike random noise, this noise exhibits structured seismic events that can overlap with the desired reflections. Wavelet Shrinkage is less effective in this case, leaving noticeable residual back-scattering noise in the recovered data. SeisFlow, however, substantially suppresses the back-scattering contamination while preserving the underlying reflection wavefield. These results show that SeisFlow can handle both severe random noise and structured coherent noise in field observations.

The Volve example further evaluates the transferability of SeisFlow to an independent field dataset. SeisFlow preserves the dominant reflection structures while effectively suppressing the noise, producing cleaner results than Wavelet Shrinkage. Together, the three examples demonstrate the applicability of SeisFlow to different types of field-data contamination and its transfer to an independent field dataset without retraining.Quantitative comparisons of the denoising results are summarized in Table~\ref{tab:field_quantitative_benchmark}.

\subsubsection{Ground-Roll Attenuation}

\begingroup\emergencystretch=1em
We next evaluate SeisFlow for ground-roll attenuation on the Oz\_25 field dataset. As shown in the first row of Figure~\ref{fig:field_ground_roll}, an identity mapping operator is used, such that the full observed data are provided as the guidance. Compared with conventional $f$--$k$ filtering, SeisFlow more effectively suppresses the ground-roll energy while preserving the underlying reflection events. However, because the strong ground-roll energy substantially overlaps with the reflection events, a small amount of ground-roll leakage into the recovered reflection wavefield remains.
\par\endgroup

To further reduce the influence of ground roll on the observation guidance, we consider a more challenging partial-observation setting, where a mask operator is applied to the observed data to exclude the ground-roll and noise regions from the observation constraint. Only the unmasked regions are used for observation consistency, while the masked regions are generated without direct measurement constraints. As shown in the second row of Figure~\ref{fig:field_ground_roll}, SeisFlow recovers more coherent seismic structures within the masked regions while simultaneously suppressing the ground-roll contamination.

This experiment further demonstrates the flexibility of the observation operator: SeisFlow can perform ground-roll attenuation using either the full observed wavefield or only partially observed regions, while recovering coherent reflection structures in regions excluded from the measurement constraint.

\subsubsection{Diffraction Separation}

\begingroup\emergencystretch=1em
We finally evaluate SeisFlow for diffraction separation on the Viking field dataset. The observed data contain both reflection and diffraction components, making their separation challenging because of their overlapping wavefield characteristics. As shown in Figure~\ref{fig:field_diffraction}, PWD largely suppresses the coherent seismic energy but fails to clearly preserve the diffraction events, resulting in a weak and noisy separation. In contrast, SeisFlow recovers a coherent reflection wavefield while retaining localized diffraction energy in the separated component. The separated diffraction also preserves the characteristic kinematic features of the diffraction events. These results further demonstrate that SeisFlow can be applied to the separation of different coherent wavefield components in field seismic data, extending its application beyond noise attenuation and reconstruction.

\par\endgroup
\section{Discussion}

The results demonstrate that a single generative prior can be adapted to multiple seismic processing problems through measurement-guided inference. Beyond this empirical capability, several questions arise: what information does the learned seismic prior provide for underdetermined problems, how is localized measurement information propagated through the generative model, and how does the balance between measurement consistency and prior constraints evolve during inference? In this section, we address these questions by examining the role of the learned prior, the Jacobian-based measurement guidance, the dynamics of guided inference, and the generalization and limitations of the learned prior.
\subsection{Role of the Generative Seismic Prior}
\label{sec:prior_role}

The results across different processing tasks reveal a common pattern: SeisFlow remains effective even when the observations provide only limited information about the desired wavefield. This is particularly evident in extreme interpolation and reconstruction, low-frequency extrapolation, severe denoising, and wavefield separation, where substantial parts of the target wavefield are either unobserved, heavily contaminated, or mixed with undesired components. This raises a fundamental question: what additional information enables SeisFlow to recover these underdetermined wavefield components?

The learned generative prior provides a natural source of such information, as it constrains the inference toward the distribution of clean seismic wavefields learned during training. The following analyses examine this role from two complementary perspectives: first, an ablation experiment tests whether the learned prior provides information beyond measurement consistency; second, an uncertainty analysis examines the variability of prior-guided reconstructions under the same observations.
\subsubsection{Ablation of the Learned Prior}
\label{sec:prior_ablation}
\begin{figure*}[htbp!]
    \centering
    \includegraphics[width=0.6\textwidth]{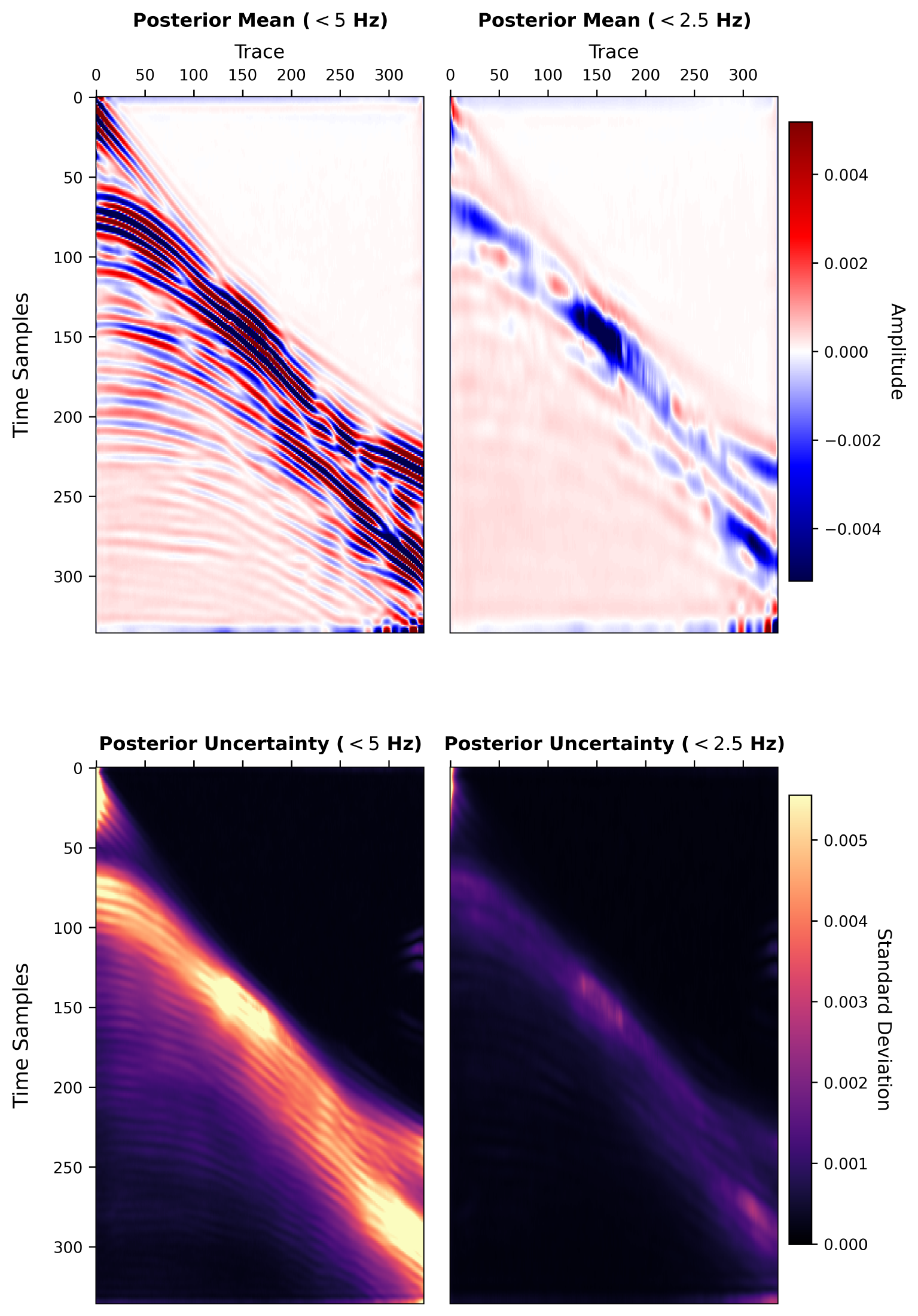}
\caption{Posterior mean and uncertainty of low-frequency extrapolation on the CGG field dataset. The results are obtained from 500 posterior samples generated using different initial noise realizations under the same observed $>5$-Hz data and observation guidance setting. The top row shows the posterior mean of the $<5$-Hz and $<2.5$-Hz components, while the bottom row shows their corresponding posterior standard deviations.}
    \label{fig:field_uncertainty}
\end{figure*}
The results across different processing tasks suggest that SeisFlow can recover seismic structures that are not fully determined by the available observations. This raises a fundamental question: how much of this capability is attributable to the learned seismic prior, rather than to measurement guidance alone? Although this role is common to the different tasks considered in this study, the low-frequency extrapolation experiments  presented in Section~\ref{sec: lowf_syn} and Section~\ref{sec: lowf_field} provides a representative example for examining it directly. In this experiment, the observations contain only high-frequency components, while the missing low-frequency information must be inferred.

The comparison with the prior-free gradient-based optimization method in this experiment provides a direct indication of the prior's contribution. Under the same observation constraint, the prior-free method can introduce low-frequency energy into the reconstruction, but the recovered components deviate substantially from the reference wavefield, particularly as the frequency decreases. In contrast, SeisFlow recovers low-frequency structures that are more consistent with the reference in both waveform and spectral characteristics. This difference indicates that observation consistency alone is insufficient to determine the missing low-frequency content; the learned prior provides additional structural information that guides the reconstruction toward plausible seismic wavefields.

More broadly, this comparison shows that the learned prior is not merely a regularizer for the optimization. Rather, it provides structural information beyond the measurements, allowing SeisFlow to constrain otherwise underdetermined components of the seismic wavefield.

\subsubsection{Uncertainty Quantification}

While the ablation experiment demonstrates the contribution of the learned prior, the underdetermined nature of the reconstruction also raises a second question: how stable are the prior-guided solutions when the observations are fixed but the initial latent state varies? We examine this variability using the same CGG field low-frequency extrapolation experiment presented in Section~\ref{sec: lowf_field}. Specifically, we generate 500 guided reconstructions from different initial noise realizations, while keeping the observed $>5$-Hz data and observation guidance setting fixed.

The ensemble mean and standard deviation of the recovered $<5$-Hz and $<2.5$-Hz components are shown in Figure~\ref{fig:field_uncertainty}. The ensemble mean exhibits coherent low-frequency structures across the different initializations, including below 2.5~Hz where the field observations contain little meaningful energy. The corresponding standard deviation reveals the remaining variability among the reconstructions, with larger variations concentrated around seismic events rather than distributed randomly across the wavefield. This indicates that the prior-guided inference produces stable large-scale structures while retaining uncertainty in less-constrained parts of the reconstruction.

\begin{figure*}[htbp!]
    \centering
    \includegraphics[width=1\textwidth]{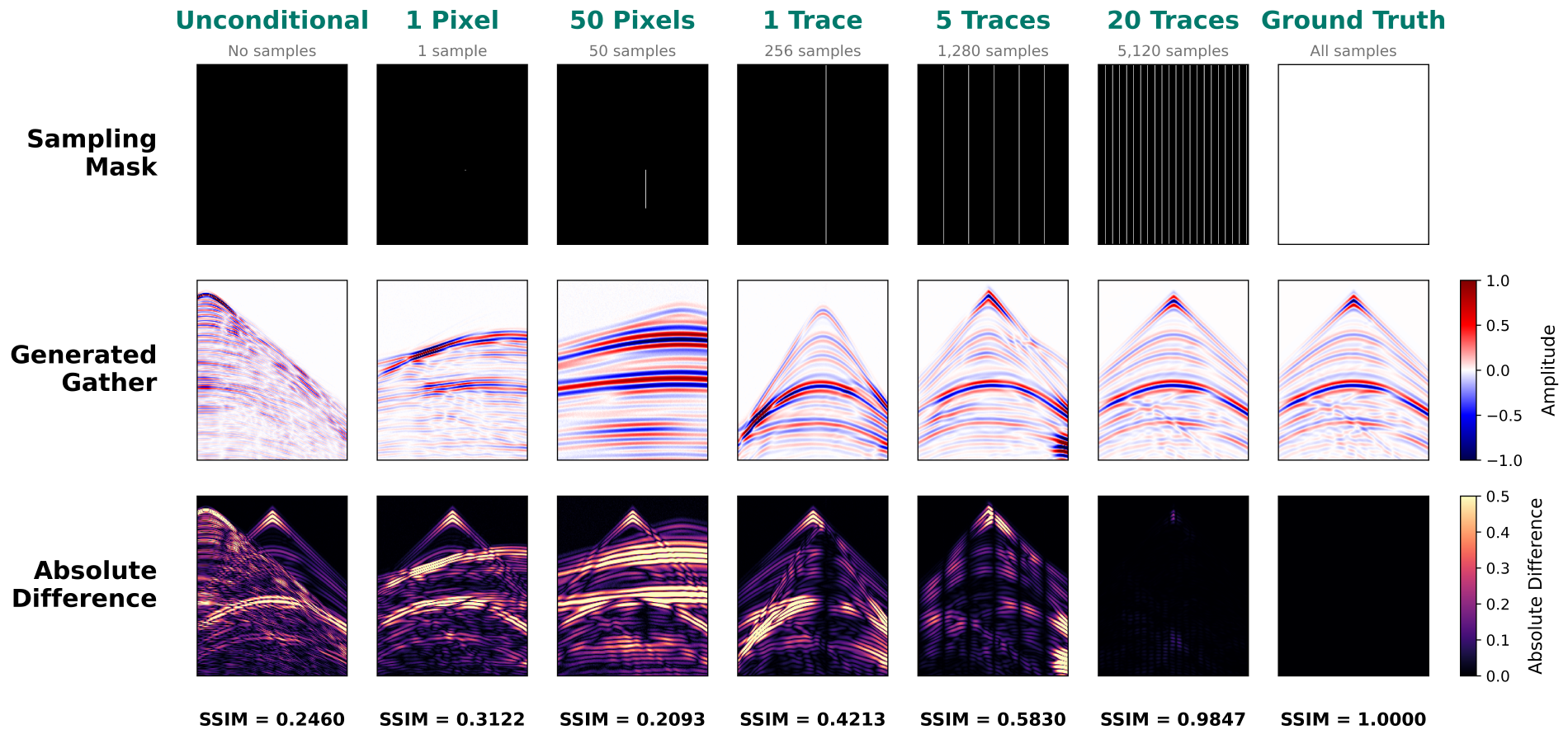}
    
\caption{Results of SeisFlow under increasingly sparse observations. From left to right: reference wavefield, observation, generated wavefield, and absolute difference. The observation coverage increases from a single pixel and 50 pixels to 1, 5, and 20 traces, followed by the full observation. The absolute-difference maps show the consistency between the generated wavefield and the available observations.}
\label{fig: one_pxiel_guidance}
\end{figure*}

\begin{figure*}[htbp!]
    \centering
    \includegraphics[width=1\textwidth]{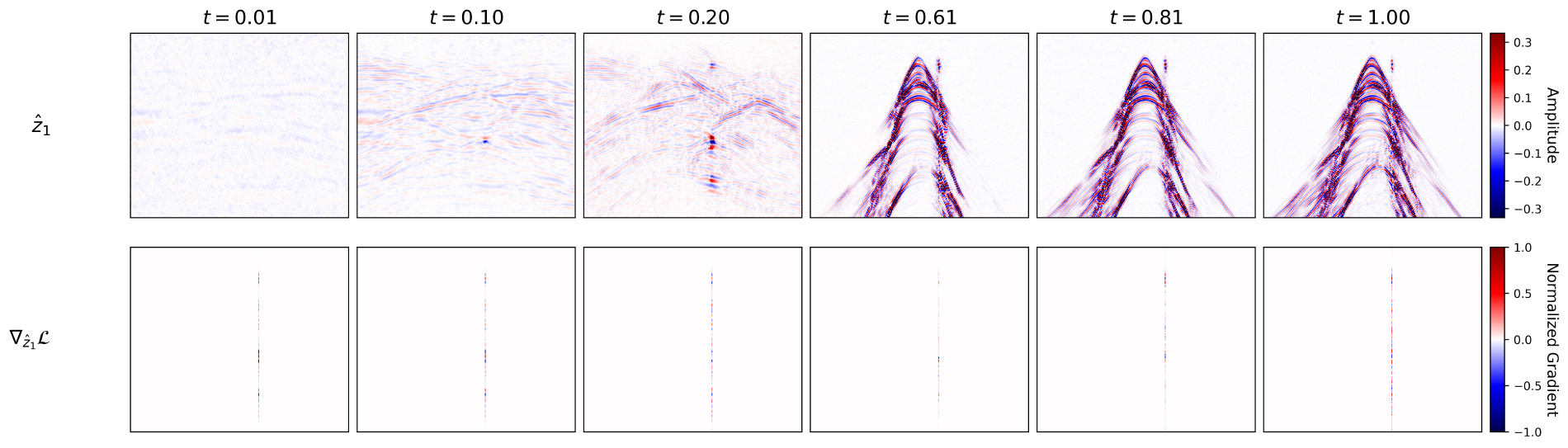}
\caption{Measurement-gradient guidance without Jacobian propagation under a one-trace observation. The observation-loss gradient is directly used for guidance and remains localized at the observed trace throughout the generative trajectory, providing limited influence on the unobserved region.}
\label{fig:interpolation_dps_gradient}
\end{figure*}

\begin{figure*}[htbp!]
    \centering
    \includegraphics[width=1\textwidth]{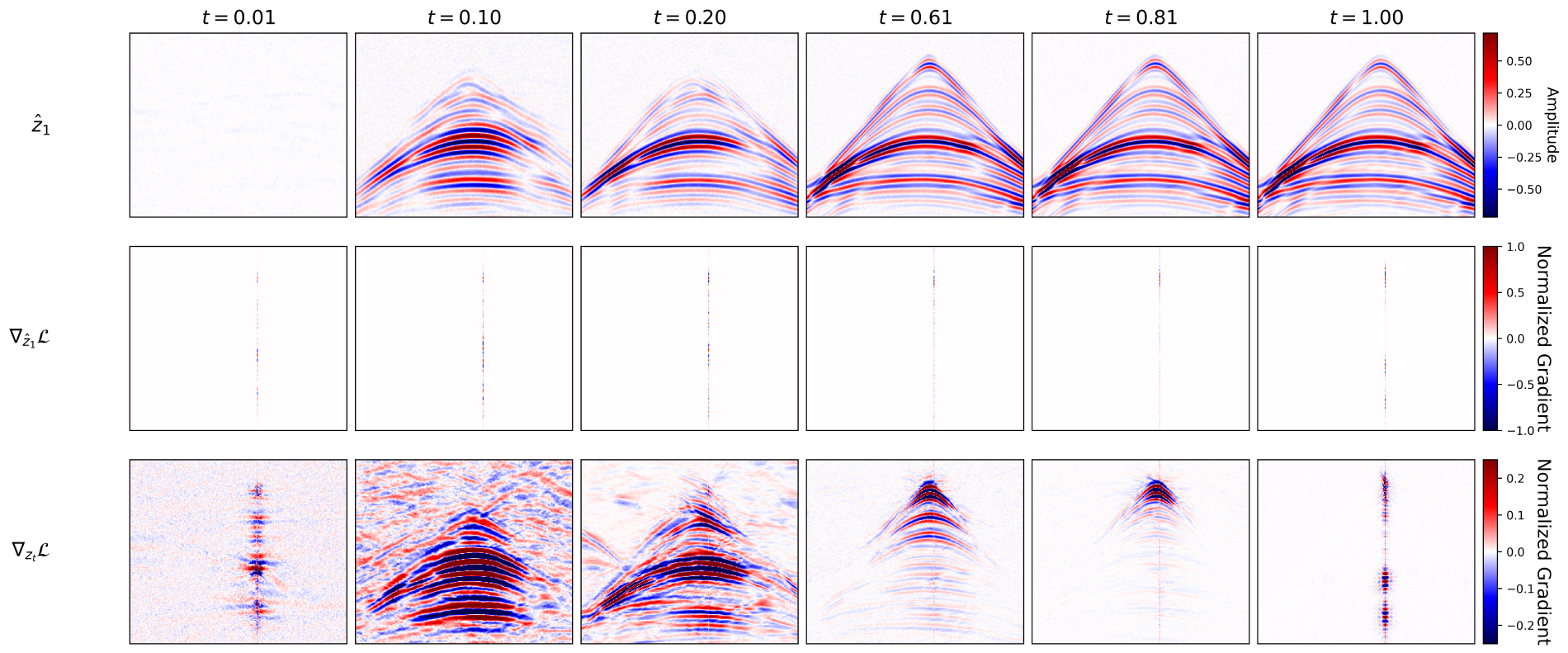}
\caption{Jacobian-based measurement guidance under a one-trace observation. From top to bottom: predicted clean wavefield, observation-loss gradient with respect to the predicted clean wavefield, and the corresponding gradient backpropagated to the latent state through the learned generative mapping. The Jacobian propagation transforms the localized measurement constraint into a spatially extended guidance signal.}
\label{fig:interpolation_gradient_propogation}
\end{figure*}
\subsection{Role of the Jacobian in Measurement Guidance}
\label{sec:gradient_propagation}
The preceding analysis shows that the learned generative prior provides information beyond the available measurements. A remaining question is how SeisFlow effectively exploits this learned prior through measurement guidance. The results show that even highly limited observations can effectively guide the generation of globally coherent wavefields, suggesting that measurement information is not used only locally but can be integrated with the structural information encoded by the generative prior. We therefore examine the role of the Jacobian of the learned generative mapping in this process. We first consider extremely sparse observations and then examine wavefield separation under an identity observation operator.
\subsubsection{Guidance Under Extremely Sparse Observations}
\label{sec:sparse_guidance}

We first examine this behavior under increasingly sparse observations. The observation coverage is progressively reduced from the full wavefield to 20, 5, and 1 traces, and further to 50 and a single observed pixel, as shown in Figure~\ref{fig: one_pxiel_guidance}. Even with a single observed pixel, the generated wavefield responds beyond the observed location while remaining consistent with the measurement. With 50 observed pixels, the problem remains highly underdetermined and the reconstruction does not recover the ground truth, but still produces a plausible wavefield. As the observation coverage increases, the reconstruction progressively approaches the ground truth, with SSIM values of 0.4213, 0.5830, and 0.9847 for 1, 5, and 20 traces, respectively. These results show that SeisFlow can effectively utilize the learned prior even when only highly limited measurements are available, with the measurements serving to guide the generated wavefield beyond their directly observed locations.

To understand how the measurement guidance interacts with the learned prior, we compare guidance with and without backpropagation through the learned generative mapping. For the one-trace interpolation example, the observation loss is evaluated only at the observed trace. Consequently, the gradient with respect to the predicted clean wavefield, $\partial \mathcal{L}/\partial \hat{\mathbf{z}}_1$, is localized at the observed trace. Without Jacobian-based backpropagation, this measurement gradient is directly used to update the current latent state:
\begin{equation}
    \mathbf{z}_t
    \leftarrow
    \mathbf{z}_t
    -
    \alpha_t
    \frac{\partial \mathcal{L}}
         {\partial \hat{\mathbf{z}}_1}.
    \label{eq:without_jacobian}
\end{equation}
Because the measurement is restricted to a single trace, the resulting guidance remains localized and has limited influence on the unobserved region, as shown in Figure~\ref{fig:interpolation_dps_gradient}.

In SeisFlow, the measurement gradient is instead backpropagated through the learned generative mapping to the current latent state. As introduced in Section~\ref{sec:methodology}, the Jacobian transforms the localized measurement gradient into a spatially extended guidance signal in the latent space. Figure~\ref{fig:interpolation_gradient_propogation} compares the predicted clean wavefield, the observation-loss gradient with respect to $\hat{\mathbf{z}}_1$, and the corresponding backpropagated gradient with respect to $\mathbf{z}_t$. While the measurement gradient remains localized at the observed trace, the Jacobian-backpropagated gradient exhibits spatially extended and structured patterns. This provides a mechanistic explanation for how localized measurements can effectively guide the generative prior toward a globally coherent wavefield.

\subsubsection{Why Does the Identity Operator Enable Wavefield Separation?}
\label{sec:identity_operator}

The wavefield separation experiments provide a more challenging test of this mechanism because the observation itself contains multiple coherent components. With an identity observation operator, the measurement enforces consistency with the complete observed wavefield but provides no explicit information about which component should be recovered. The separation therefore depends on how the measurement constraint interacts with the learned seismic prior.

\begin{figure*}[htbp!]
    \centering
    \includegraphics[width=1\textwidth]{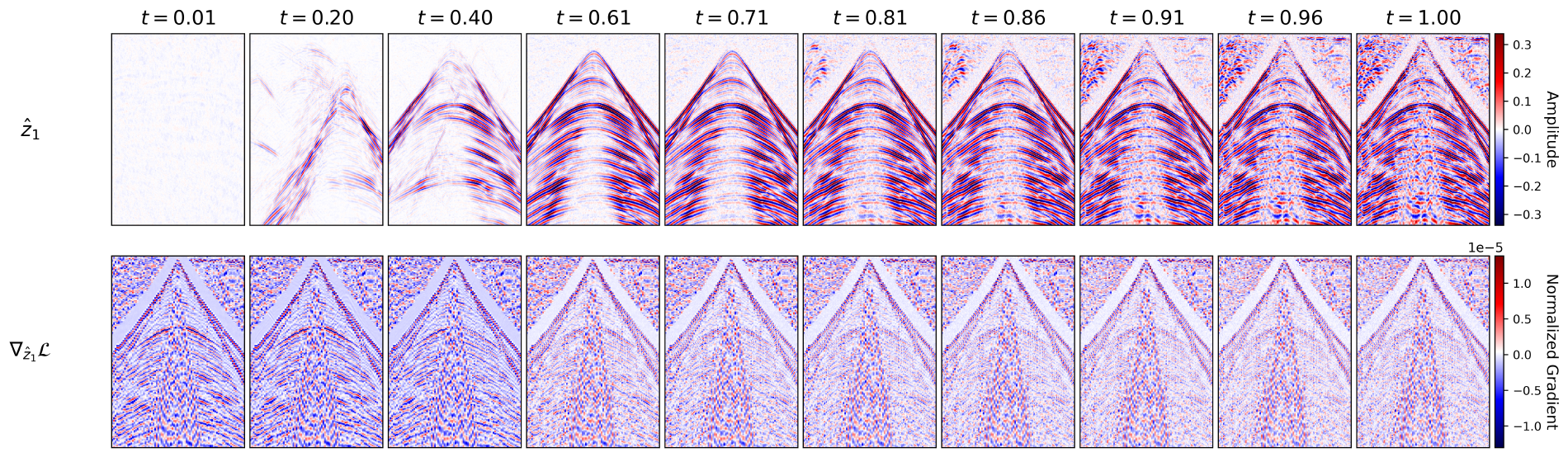}
\caption{Measurement-gradient guidance without Jacobian propagation under an identity observation operator. The measurement gradient is dominated by the observed wavefield mixture, providing limited separation of the desired and undesired components.}
    \label{fig:identity_dps_guidance}
\end{figure*}

\begin{figure*}[htbp!]
    \centering
    \includegraphics[width=1\textwidth]{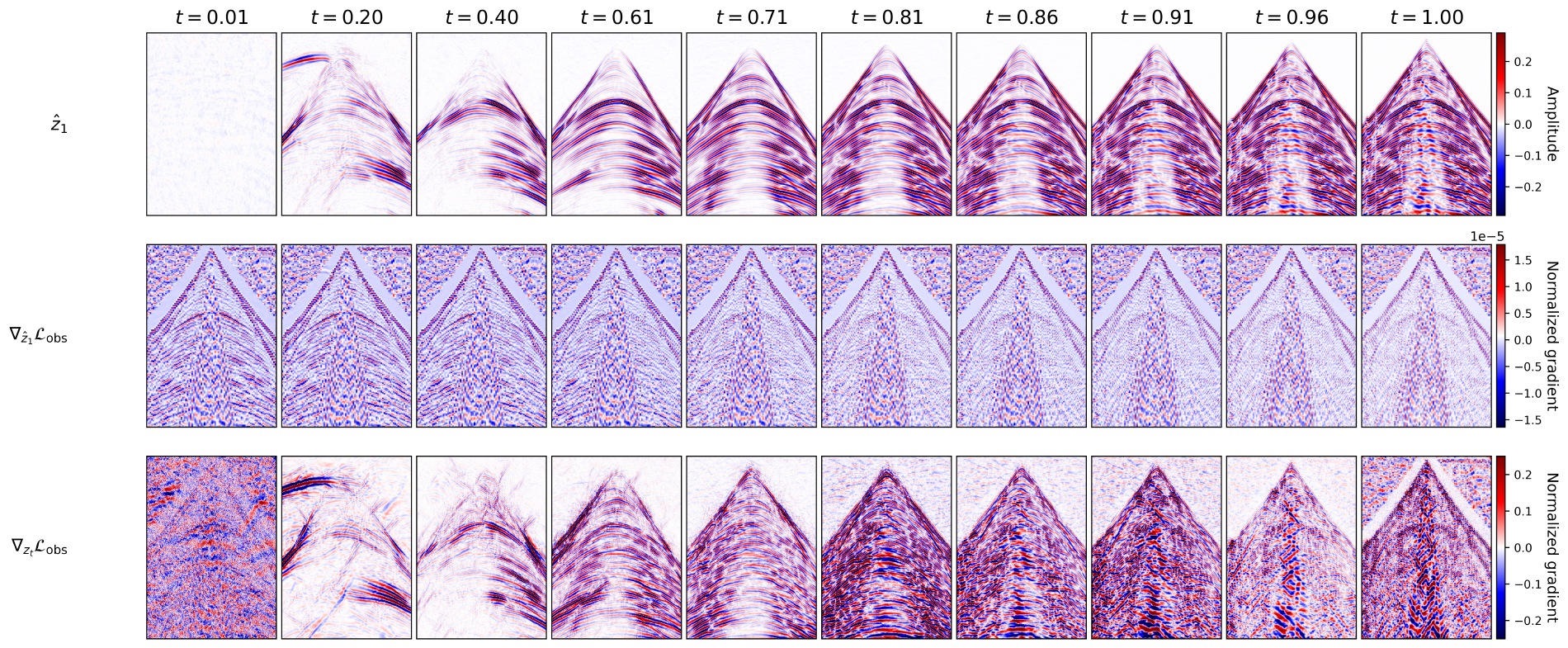}
\caption{Jacobian-based measurement guidance under an identity observation operator. From top to bottom: predicted clean wavefield, measurement gradient with respect to the predicted wavefield, and the corresponding Jacobian-transformed gradient in the latent space. The Jacobian-based guidance enables the learned prior to resolve the observed wavefield mixture into a coherent clean component.}
    \label{fig:identity_guidance}
\end{figure*}

Figure~\ref{fig:identity_dps_guidance} shows the guidance without Jacobian propagation. Because the measurement gradient directly reflects the mixed observation, it provides no mechanism to distinguish the desired component from the undesired one. In contrast, Jacobian-based guidance transforms the same measurement constraint through the learned generative mapping, producing a structured latent-space update, as shown in Figure~\ref{fig:identity_guidance}. Combined with the learned prior, this allows the generative trajectory to favor wavefield structures consistent with the desired component while remaining constrained by the observed mixture.

Thus, the identity operator does not provide the separation information itself. Rather, the separation emerges from the interaction between the mixed measurement, the Jacobian-based guidance, and the structural information encoded by the learned prior.

\subsection{Inference Dynamics and Early Stopping}
\label{sec:inference_dynamics}

\subsubsection{Sensitivity to the Starting Timestep}
\label{sec:starting_timestep}

The guided generation involves several inference parameters, including the number of ODE steps, the starting timestep, and the guidance step size. Here, we investigate how the starting timestep affects the guided generation. Starting from different timesteps, we rescale the sampling trajectory such that the same number of inference steps is used for each starting point, allowing the effect of the starting timestep to be examined under a comparable inference budget.

\begin{figure*}[htbp!]
    \centering
    \includegraphics[width=1\textwidth]{
        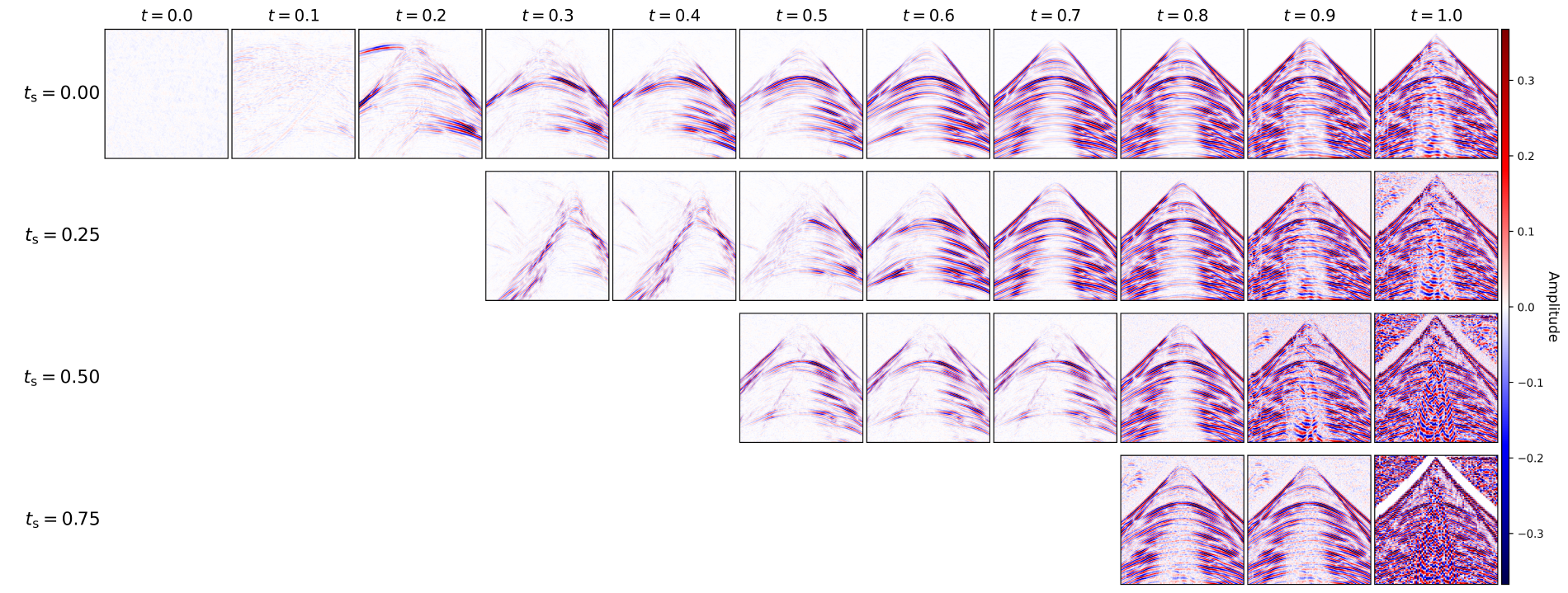
    }
    \caption{Effect of the starting timestep on the ground-roll attenuation. Each row corresponds to a different starting timestep $t_{\mathrm{inj}}$, while the columns show the generated wavefields along the common FM-time axis. The sampling trajectories are rescaled to use the same number of inference steps, allowing the effect of the starting timestep to be examined independently of the inference budget.}
    \label{fig:injection_timestep}
\end{figure*}

As shown in Figure~\ref{fig:injection_timestep}, starting the inference earlier provides a longer trajectory for the learned prior to progressively shape the reconstruction. In contrast, a later starting point leaves less room for the generative dynamics to modify the initial state, resulting in greater dependence on the initial observation-constrained solution.

These results indicate that the starting timestep controls the extent of prior injection during inference. Earlier starting points allow more extensive prior-guided refinement, whereas later starting points preserve more of the initial observation-constrained state.

\subsubsection{Overfitting and Early Stopping}
\label{sec:early_stopping}

\begin{figure*}[htbp!]
    \centering
    \includegraphics[width=1\textwidth]{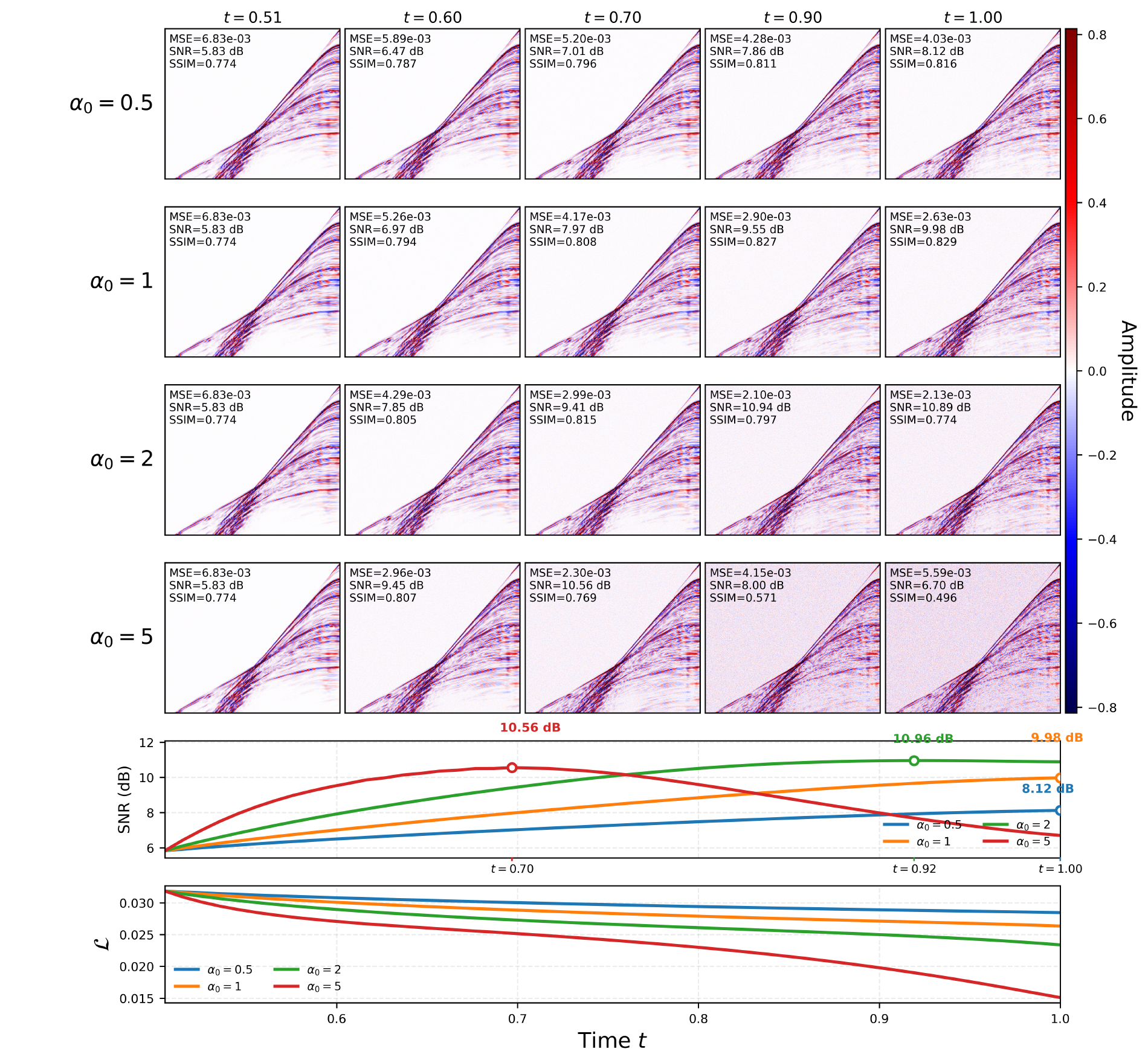}
\caption{Effect of the observation-guidance learning rate on the reconstruction during inference. The top panels show reconstructions at different inference times for four learning rates. The middle panel shows the corresponding SNR evolution, and the bottom panel shows the observation loss. Although the observation loss decreases continuously, stronger guidance can cause the reconstruction quality to peak earlier and subsequently degrade, illustrating the role of early stopping.}
\label{fig:early_stopping}
\end{figure*}

Effective guided generation requires not only observation consistency but also preservation of the learned seismic prior. We investigate this behavior using the observed data from the synthetic denoising experiment by varying the guidance step size$\mathbf{\alpha}_0$ while keeping all other inference parameters unchanged, as shown in Figure~\ref{fig:early_stopping}.

The observation-consistency loss decreases continuously with inference time for all learning rates, indicating progressively stronger agreement with the observation. However, reconstruction quality does not improve monotonically with observation consistency. For weak guidance ($\mathbf{\alpha}_0=0$ and $\mathbf{\alpha}_0=1$), the reconstruction continues to improve throughout the trajectory. With stronger guidance, the optimal stopping point occurs earlier. In particular, for $\mathbf{\alpha}_0 = 5$, the SNR reaches a maximum of 10.56~dB at approximately $t=0.70$ and subsequently decreases despite the continued reduction of the observation loss.

This result demonstrates that excessive optimization of observation consistency can degrade the prior-consistent reconstruction. The optimal stopping point therefore depends on the guidance strength: stronger measurement guidance requires earlier stopping to avoid overfitting the observation.

\subsection{Generalization, Failure Cases, and Future Vision}
\label{sec:generalization_limitations}

The field-data results demonstrate that the fixed synthetic-trained SeisFlow model can be transferred to previously unseen field datasets without task- or dataset-specific retraining. However, this transferability has clear limits. The learned prior is not expected to fully cover the distribution of field seismic data, particularly when field-specific noise, acquisition effects, or geological structures fall outside the training distribution. The reliability of the reconstruction therefore depends on both the coverage of the learned prior and the information available in the observations.

\begin{figure*}[htbp!]
    \centering

    \subfloat[]
    {
        \includegraphics[width=0.47\textwidth]{
            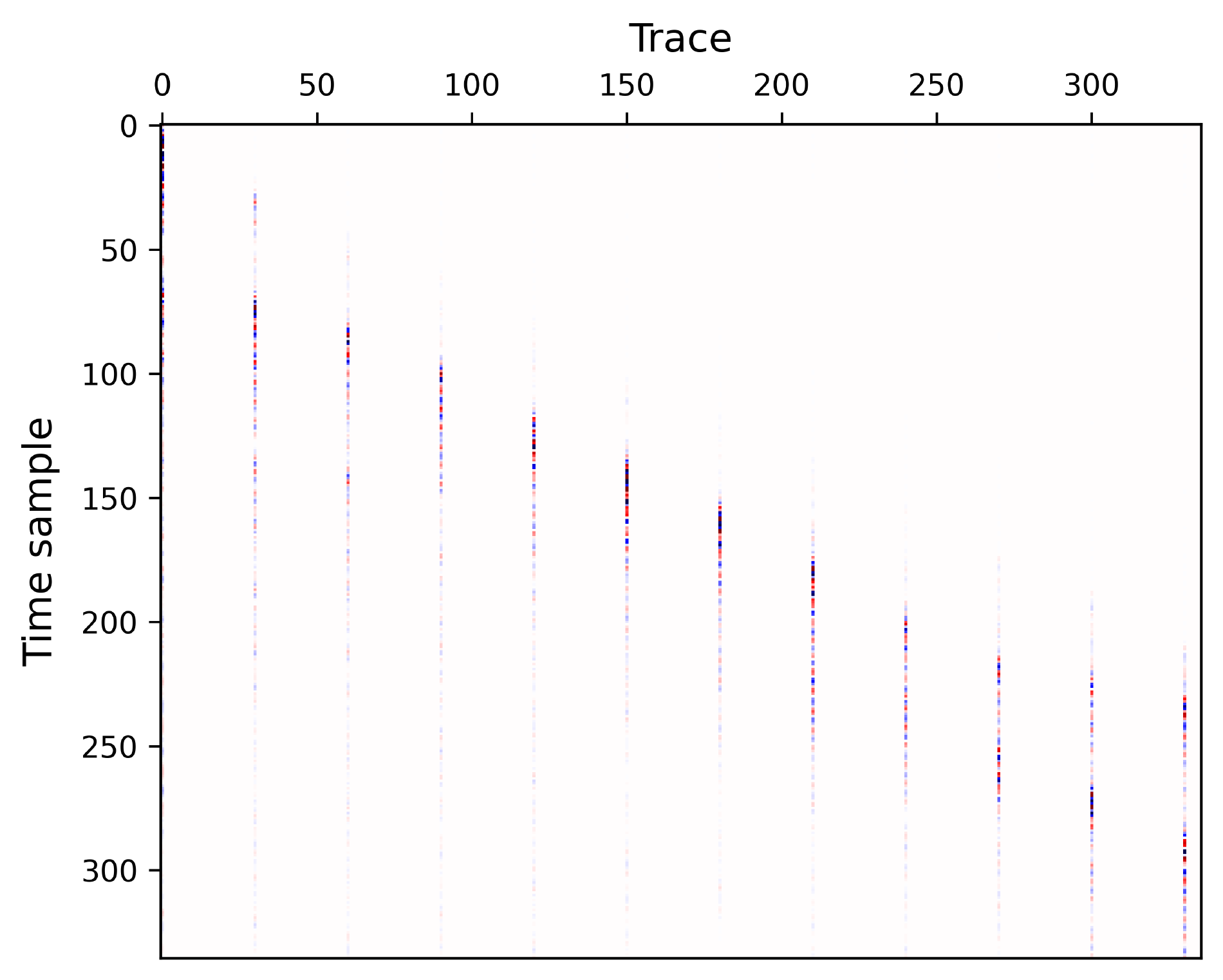
        }
        \label{fig:one_trace_failure_observation}
    }
  \subfloat[]
    {
        \includegraphics[width=0.47\textwidth]{
            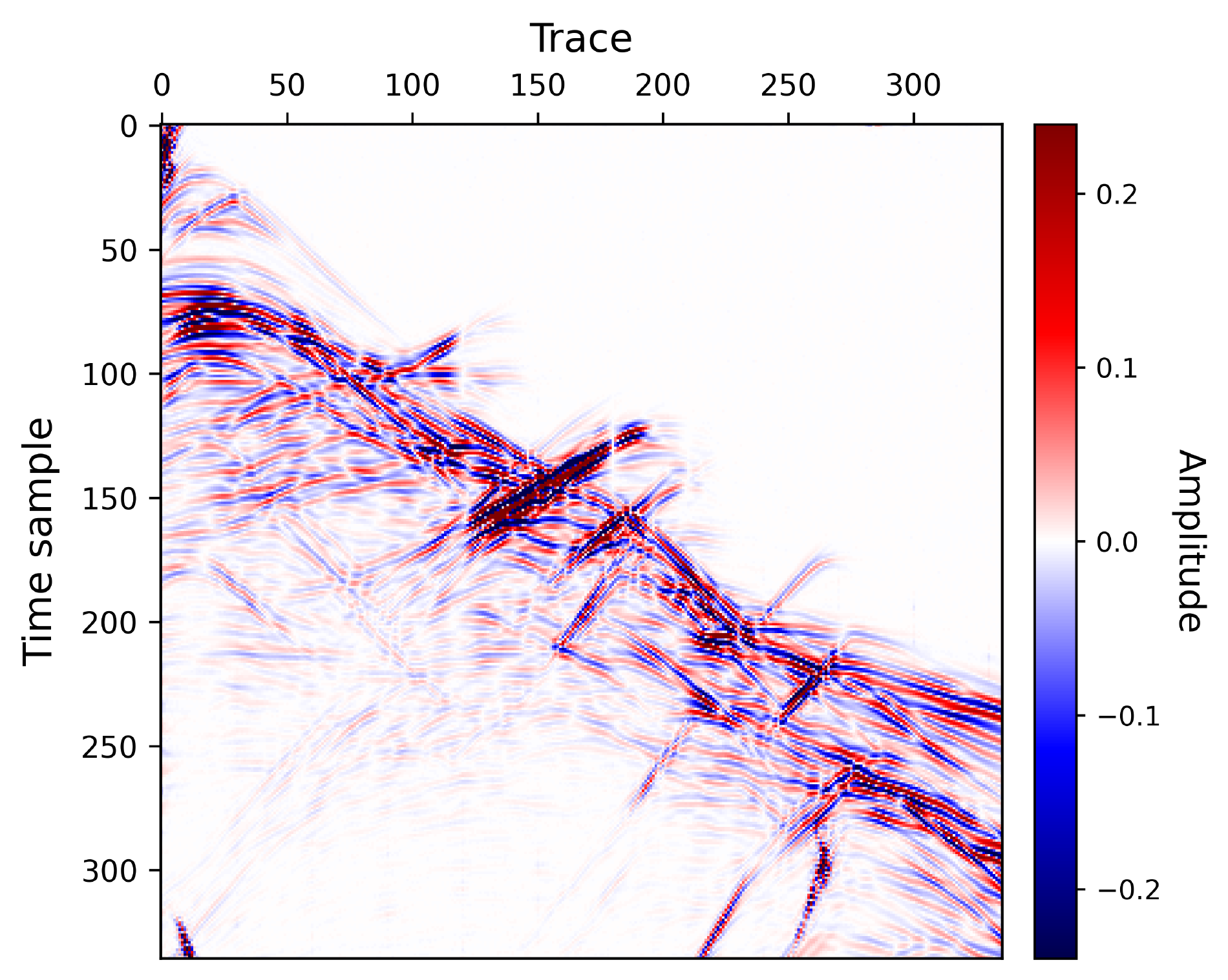
        }
        \label{fig:one_trace_failure_result}
    }

    \caption{Failure case of SeisFlow under extremely sparse observation guidance on the CGG field dataset. (a) One-trace observation containing a clear hyperbolic event. (b) Corresponding SeisFlow reconstruction, showing substantial incoherent structures away from the observed trace.}
    \label{fig:one_trace_failure}
\end{figure*}

This limitation becomes evident in the one-trace CGG field example shown in Figure~\ref{fig:one_trace_failure}. Although the observed trace contains a clear hyperbolic event, the generated wavefield exhibits substantial incoherent structures outside the observed trace. With such an extremely sparse observation, the measurement provides little constraint on the unobserved region, while the learned prior does not fully cover the field-specific wavefield distribution. This example therefore illustrates a fundamental limitation of prior-guided inference: when both observation information and prior coverage are insufficient, the generated wavefield can deviate substantially from the true solution.

\begingroup\emergencystretch=1em
This limitation also points to a natural direction for future development. Increasing the scale and diversity of physics-based synthetic simulations could progressively expand the coverage of the learned seismic prior, while the measurement-guided inference framework itself can remain unchanged. A broader prior could then support additional seismic processing and wavefield-separation problems, including multiple separation, deblending, P--S wave separation, and upgoing--downgoing wavefield separation. Such a scalable generative prior provides a potential path toward a seismic generative foundation model that is trained once on a broad distribution of seismic wavefields and adapted to diverse observations and processing objectives at inference time.
\par\endgroup

\section{Conclusion}
\label{sec:conclusion}

We proposed SeisFlow, a reusable generative-prior framework for unified multi-task seismic processing. SeisFlow learns a single FM prior from clean, full-band physics-based synthetic seismic wavefields and adapts it to different processing objectives through task-specific observation operators. The same pretrained prior addresses seismic interpolation, low-frequency extrapolation, denoising, ground-roll attenuation, and diffraction separation without task- or dataset-specific retraining.

Our results show that SeisFlow can recover coherent seismic wavefields under highly incomplete, contaminated, and ambiguous observations. The Jacobian-based measurement guidance enables localized observations to influence the global generated wavefield, allowing the learned prior to be effectively exploited when measurements provide limited information. The successful transfer to four previously unseen synthetic datasets and four field datasets further demonstrates the portability of the synthetic-trained prior. At the same time, failure under extremely sparse field observations highlights the importance of both informative measurements and sufficient prior coverage.

These results establish a reusable paradigm in which a broadly learned seismic prior is trained once and adapted to diverse observations and processing objectives at inference time. Expanding the scale and diversity of physics-based synthetic simulations provides a natural path toward broader prior coverage and, ultimately, a seismic generative foundation model.

\section{Data Availability}
The SeisFlow code and model checkpoints will be released after peer review is complete.

\bibliographystyle{unsrt}
\bibliography{references}

\clearpage
\appendix
\section{Supplementary Information}

\subsection{Additional Training Data Examples}

\begin{figure*}[htbp!]
    \centering
    \includegraphics[width=0.7\textwidth]{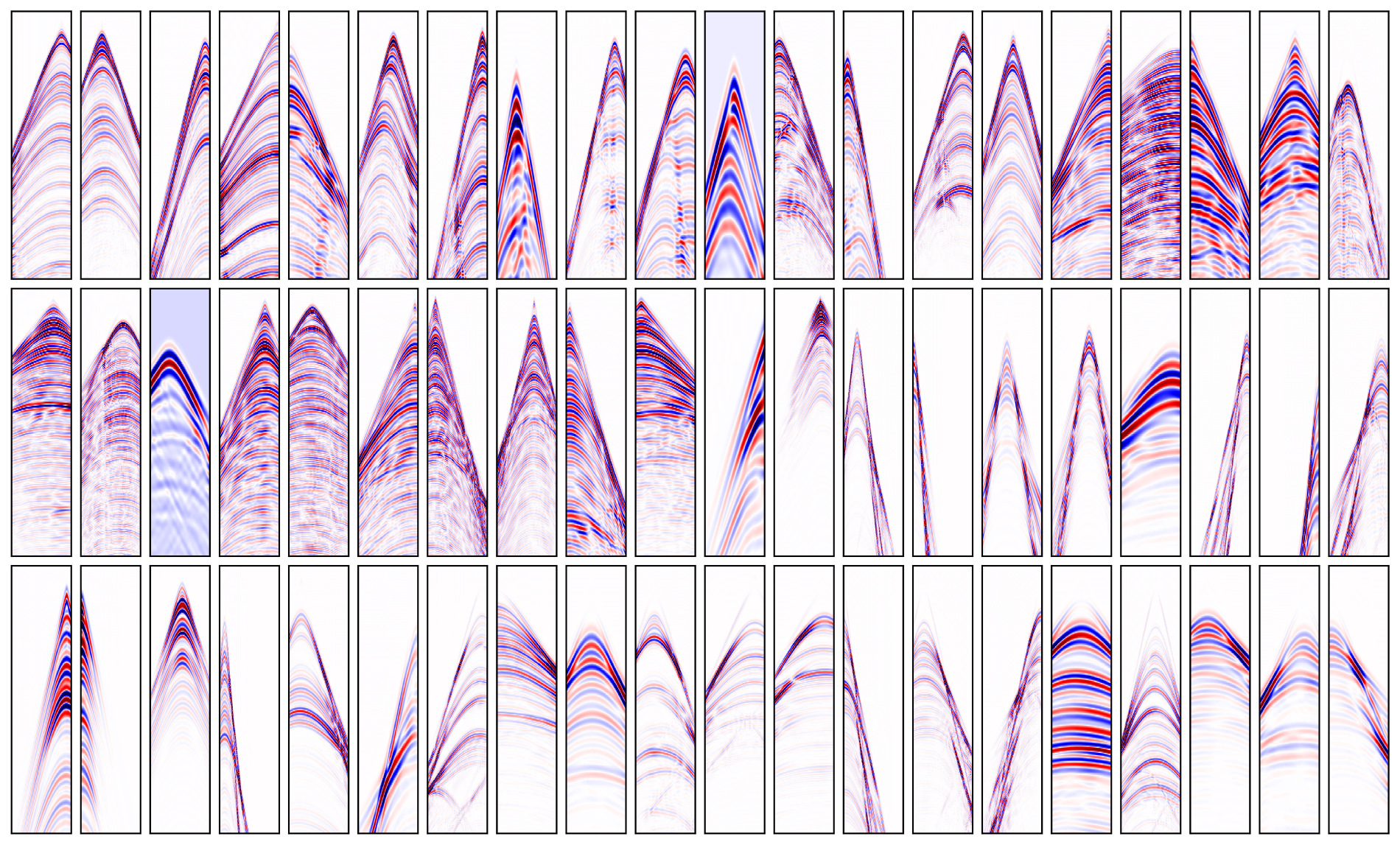}
    \caption{Representative common-shot gathers from the synthetic training dataset used to learn the SeisFlow seismic prior. The samples illustrate the diversity of clean, full-band seismic wavefields arising from variations in geological structures, velocity models, source characteristics, and acquisition configurations. All gathers are generated using acoustic finite-difference forward modeling and contain no intentionally introduced processing-specific degradations.}
    \label{fig:shotgather_training_samples}
\end{figure*}

\begin{figure*}[htbp!]
    \centering
    \includegraphics[width=0.7\textwidth]{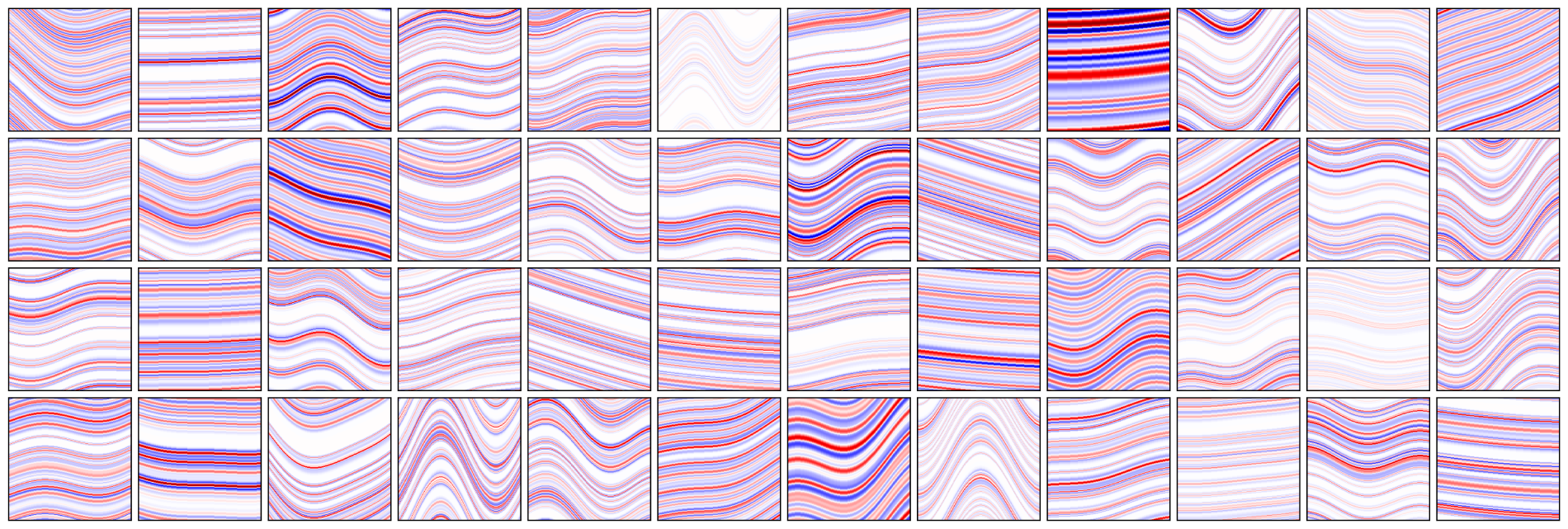}
    \caption{Representative common-offset reflection wavefields from the synthetic training dataset.}
    \label{fig:common_offset_training_samples}
\end{figure*}

Figure~\ref{fig:shotgather_training_samples} shows representative examples of the synthetic common-shot wavefields used to train the SeisFlow prior. Figure~\ref{fig:common_offset_training_samples} shows representative examples of the synthetic common-offset wavefields used for the diffraction-separation prior. The simulation parameters and data-generation procedures are summarized in Table~\ref{tab:training_data_shotgathers}.
\begin{table*}[t]
\centering

\caption{Summary of the velocity-model, wavefield simulation, source, acquisition, and preprocessing settings used to construct the common-shot training dataset.}
\label{tab:training_data_shotgathers}

\renewcommand{\arraystretch}{1.15}
\setlength{\tabcolsep}{2pt}

\begin{tabular}{|>{\raggedright\arraybackslash}p{0.22\textwidth}|>{\centering\arraybackslash}p{0.24\textwidth}|>{\centering\arraybackslash}p{0.24\textwidth}|>{\centering\arraybackslash}p{0.24\textwidth}|}
\hline

\textbf{Parameter}
& \textbf{Otway}
& \textbf{CGG}
& \textbf{Overthrust} \\

\hline

\multicolumn{4}{|l|}{\textit{Velocity model}} \\

Number of velocity models
& 3,000
& 6,000
& 3,000 \\

Geological structures
& Thin-layered structures with faults
& CGG fault structures
& Overthrust structures \\

Lateral spatial scaling& 1--4$\times$&  1--4$\times$& 1--8$\times$\\

\hline

\multicolumn{4}{|l|}{\textit{Wavefield simulation}} \\

Wavefield physics
& \multicolumn{3}{|c|}{Acoustic} \\

Forward modeling
& \multicolumn{3}{|c|}{8th-order finite-difference} \\

Temporal samples ($n_t$)
& \multicolumn{3}{|c|}{1024} \\

Spatial sampling ($\Delta x$)
& 3.125--6.25 m
& 3.125--6.25 m
& 3.125 m \\

Temporal sampling ($\Delta t$)
& \multicolumn{3}{|c|}{0.002 s} \\

Source wavelet
& \multicolumn{3}{|c|}{Ricker} \\

Dominant frequency
& \multicolumn{3}{|c|}{2.5--25 Hz} \\
Boundary 
& \multicolumn{3}{|c|}{Free surface} \\

\hline
\end{tabular}
\end{table*}

\begin{table*}[t]
\ContinuedFloat
\centering

\caption{Summary of the velocity-model, wavefield simulation, source, acquisition, and preprocessing settings used to construct the common-shot training dataset.}

\renewcommand{\arraystretch}{1.15}
\setlength{\tabcolsep}{2pt}

\begin{tabular}{|>{\raggedright\arraybackslash}p{0.22\textwidth}|>{\centering\arraybackslash}p{0.24\textwidth}|>{\centering\arraybackslash}p{0.24\textwidth}|>{\centering\arraybackslash}p{0.24\textwidth}|}
\hline

\textbf{Parameter}
& \textbf{Otway}
& \textbf{CGG}
& \textbf{Overthrust} \\

\hline

\multicolumn{4}{|l|}{\textit{Source configuration}} \\

Number of shots
& \multicolumn{3}{|c|}{1} \\

Sources per shot
& \multicolumn{3}{|c|}{1} \\

Source location
& \multicolumn{3}{|c|}{Random within the lateral model extent} \\

Source depth
& \multicolumn{3}{|c|}{1 grid point} \\

\hline

\multicolumn{4}{|l|}{\textit{Receiver / acquisition configuration}} \\

Receiver recording
& \multicolumn{3}{|c|}{Full time-series} \\

Number of receivers
& \multicolumn{3}{|c|}{$n_y$} \\

Receiver spacing
& \multicolumn{3}{|c|}{$\Delta x$} \\

Receiver depth
& \multicolumn{3}{|c|}{0 grid point} \\

Receiver coverage
& \multicolumn{3}{|c|}{Full aperture} \\

\hline

\multicolumn{4}{|l|}{\textit{Data preprocessing}} \\

Direct-wave removal
& \multicolumn{3}{|c|}{Full wavefield $-$ direct wave} \\

Spatial cropping
& \multicolumn{3}{|c|}{Random, $\geq256$ traces} \\

Temporal cropping
& \multicolumn{3}{|c|}{Random length, $\geq512$ samples} \\

Crop positioning
& \multicolumn{3}{|c|}{Source-aware random cropping} \\

Temporal starting position
& \multicolumn{3}{|c|}{$t_0=0$} \\

Final training size
& \multicolumn{3}{|c|}{$256\times256$} \\

Resampling
& \multicolumn{3}{|c|}{Area interpolation} \\

\hline
\end{tabular}

\end{table*}

\begin{table*}[t]
\centering
\caption{Summary of the inference settings used for all SeisFlow experiments. For each seismic processing task, the synthetic and field-data examples are listed together with the corresponding FM ODE steps, starting timestep, initial latent learning rate, and learning-rate decay factor.}
\label{tab:inference_settings}

\resizebox{\textwidth}{!}{%
\begin{tabular}{|l|l|l|c|c|l|c|}
\hline
\textbf{Task}
& \textbf{Data}
& \textbf{Example}
& \textbf{ODE steps}
& \textbf{Starting timestep}
& $\boldsymbol{\alpha}_0$
& $\boldsymbol{\gamma}$
\\
\hline

\multirow{8}{*}{Seismic interpolation}
& Arid Acoustic
& Regular Interpolation (95\% missing) & 200 & 0 & 1   & 0.5  \\
& 
& Irregular Interpolation (95\% missing) & 200 & 0 & 1   & 0.5  \\
&
& Regular Reconstruction (50\% missing)  & 200 & 0 & 1   & 0.5  \\
&
& Irregular Reconstruction (53\% missing) & 200 & 0 & 1   & 0.5  \\

\cline{2-7}

& CGG 
&Regular Interpolation (80\% missing) & 200 & 0   & 1   & 0.25 \\
&
&Regular Interpolation (90\% missing) & 400 & 0 & 0.5 & 0.25 \\
&
&Regular Reconstruction (50\% missing) & 200 & 0 & 1 & 0.25 \\
&
&Irregular Reconstruction (46.4\% missing) & 200 & 150 & 0.8 & 0 \\

\hline

\multirow{2}{*}{Low-frequency extrapolation}
& Overthrust
& -- & 300 & 0 & 0.7 & 0.05 \\

\cline{2-7}
& CGG
& -- & 300 & 0 & 0.4 & 0.25 \\

\hline

\multirow{6}{*}{Seismic denoising}
& BP 2004
& Random Noise (10 dB) & 100 & 50 & 1 & 0.25 \\
&
& Random Noise (0.1 dB) & 100 & 50 & 1 & 0.5 \\
&
& Bad Traces & 100 & 50 & 1 & 0.25 \\

\cline{2-7}

& CGG
& Random Noise (0.1 dB) & 100 & 50 & 1 & 0.5 \\
&
& CGG with back-scattering noise & 200 & 150 & 1 & 0.15 \\

\cline{2-7}

& Volve
& -- & 200 & 150 & 1 & 0.15 \\

\hline

\multirow{4}{*}{Ground-roll attenuation}
& Arid Elastic
& Weak ground roll (10\%) & 200 & 0 & 1 & 0 \\
&
& Strong ground roll (50\%) & 200 & 0 & 1 & 0 \\

\cline{2-7}

& Oz 25
& Direct denoising & 100 & 0 & 1 & 0 \\
&
& Using mask & 300 & 0 & 0.5 & 0 \\

\hline

\multirow{2}{*}{Diffraction separation}
& Pluto
& -- & 200 & 100 & 3.5 & 0.2 \\

\cline{2-7}
& Viking
& -- & 220 & 120 & 1 & 0 \\

\\

\hline
\end{tabular}%
}
\end{table*}

\subsection{Samples from the Learned Seismic Prior}

\begin{figure*}[htbp!]
    \centering
    \includegraphics[width=0.7\textwidth]{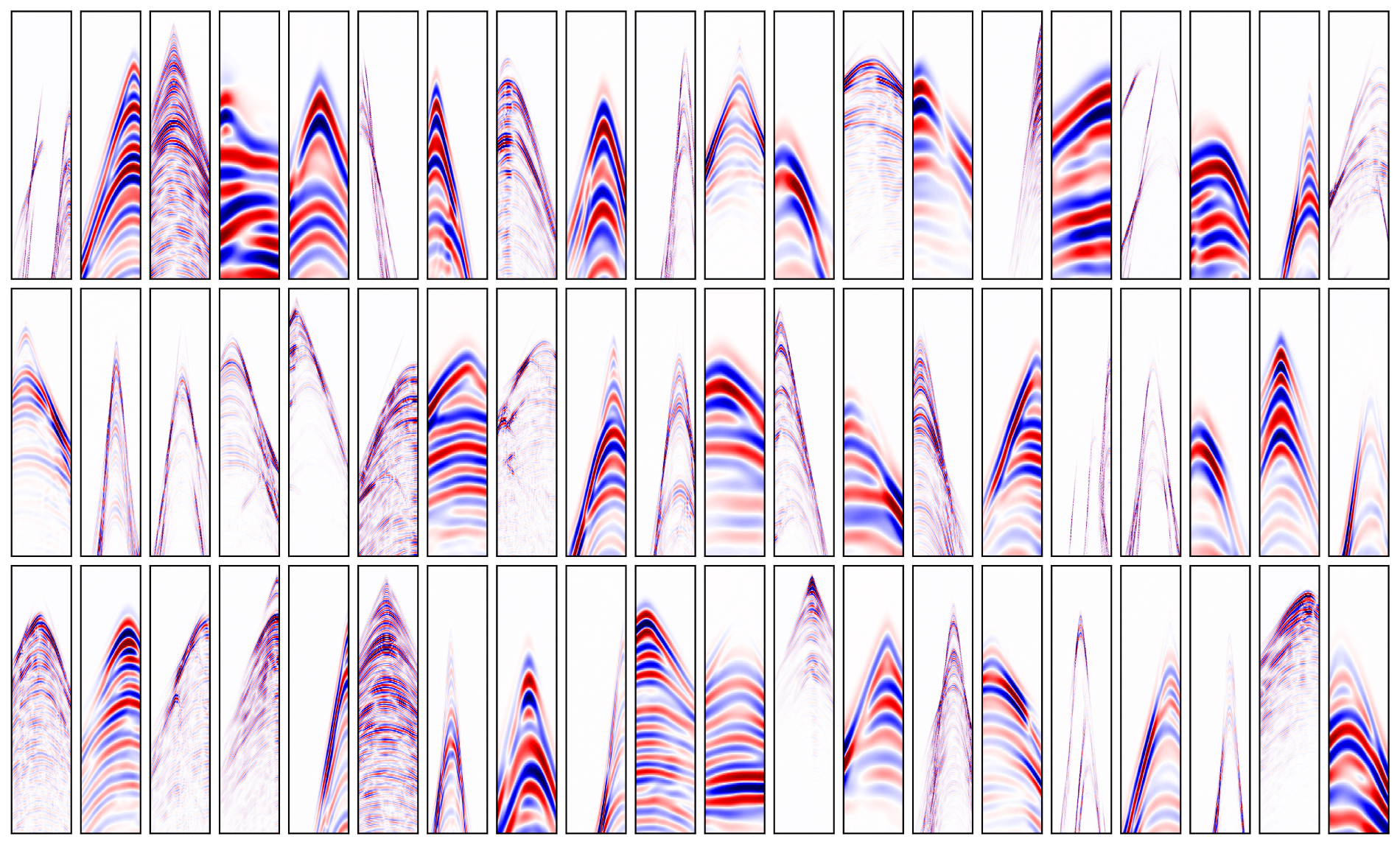}
    \caption{Representative unconditional common-shot gathers generated from the learned SeisFlow seismic prior.}
    \label{fig:shotgather_prior_generations}
\end{figure*}

\begin{figure*}[htbp!]
    \centering
    \includegraphics[width=0.7\textwidth]{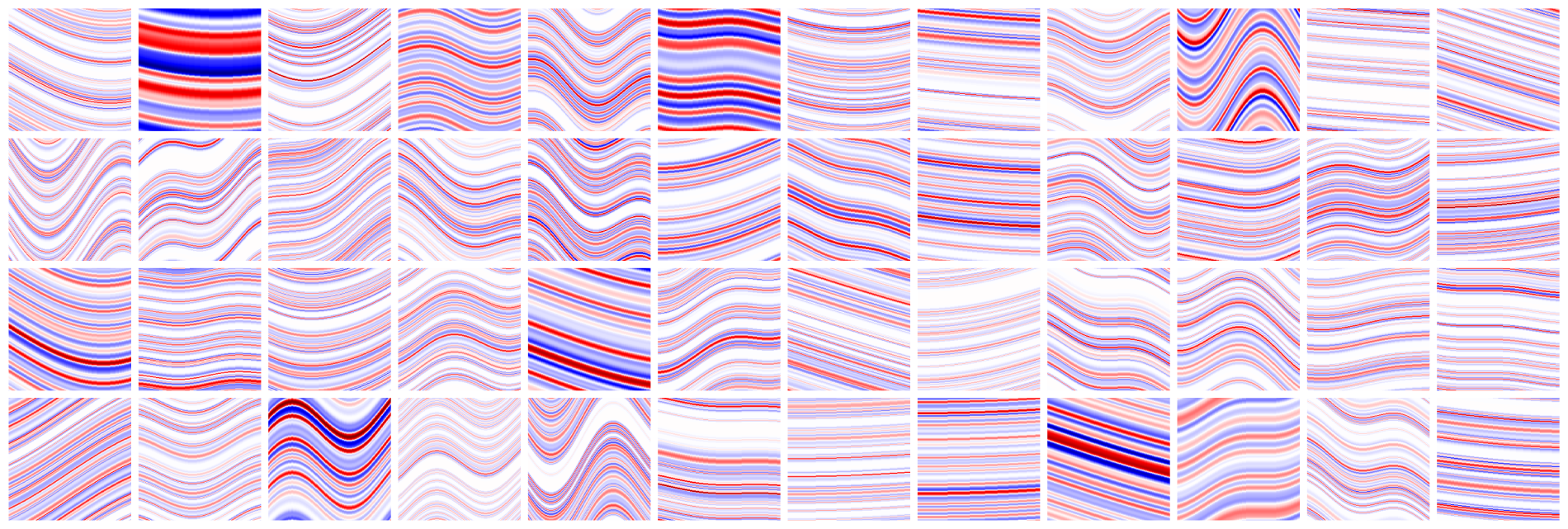}
    \caption{Representative unconditional common-offset reflection wavefields generated from the learned SeisFlow seismic prior.}
    \label{fig:common_offset_prior_generations}
\end{figure*}

Figures~\ref{fig:shotgather_prior_generations} and \ref{fig:common_offset_prior_generations} show representative samples generated from the pretrained SeisFlow model without measurement guidance. These samples illustrate the seismic structures represented by the learned common-shot and common-offset priors.


\subsection{Inference Settings}

Table~\ref{tab:inference_settings} summarizes the inference parameters used in all SeisFlow experiments, including the number of FM ODE steps, starting timestep, initial guidance learning rate, and learning-rate decay factor.
\end{document}